\documentclass{ifcolog}

\usepackage{makeidx}
\usepackage{cite}
\usepackage{amsmath,amssymb,amsfonts,amsthm}
\usepackage{braket}
\usepackage{wasysym}
\usepackage{marvosym}
\usepackage{textcomp}
\usepackage{xcolor}
\usepackage{nameref,amsfonts,placeins}
\usepackage{xspace}
\usepackage{relsize}
\usepackage{hyperref}
\usepackage[most]{tcolorbox}
\usepackage{listings}
\usepackage[T1]{fontenc}
\usepackage{dsfont}
\usepackage{ifthen}
\usepackage{Coq}
\usepackage{thmtools}
\usepackage{thm-restate}
\usepackage{tikz}
\usepackage{pgfplots}
\pgfplotsset{compat=1.17}
\usetikzlibrary{arrows.meta,positioning,decorations.pathreplacing}
\newtheorem{theorem}{Theorem}

\newtheorem{remark}{Remark}

\newcommand{\plainname}{Gluon W}
\newcommand{\name}{\plainname\xspace}
\newtheorem*{theorem*}{Theorem} 
\newtheorem*{lemma*}{Lemma}    

\title{\name:\protect \\A Cryptocurrency Stabilization Protocol}

\titlerunning{Gluon W}

\addauthor[zahnentferner@gmail.com]
  {Joachim Zahnentferner}
  {The Stable Order}

\addauthor[ldgaetano@protonmail.com]
  {Luca D'Angelo}
  {The Stable Order}

\addauthor[mshaheer@alumni.cmu.edu]
  {Mohammad Shaheer}
  {Carnegie Mellon University in Qatar and The Stable Order}

\addauthor[giselle@cmu.edu]
  {Giselle Reis}
  {Carnegie Mellon University in Qatar}

\authorrunning{Zahnentferner and L. D'Angelo and M. Shaheer and G. Reis}

\titlethanks{We are grateful to the Sui Foundation and Cardano's Catalyst for grants that partially supported this research.
  We would like to thank: Kii, Sangeet, Hammerman, and nkz for the implementation on Ergo;
  Krasavice Blasen for the Python Simulation and the audit of the Ergo implementation;
  Michael for testing the Ergo implementation.
  The main responsibilities of the authors were:
  Zahnentferner -- invention and description of Gluon and supervision of the work on proving the stability theorems;
  Luca D'Angelo -- proofs of the stability theorems and implementation on Ergo;
  Mohammad Shaheer -- formal verification of the proofs in Rocq;
  Giselle Reis -- supervision and mentoring of the formal verification.}

\begin{document}
\maketitle

\begin{abstract}
    This paper introduces \name, a novel stablecoin protocol inspired by nuclear physics
    and named after the particle responsible for the stability of matter in the universe. The key idea
    in \name is to split (as in nuclear fission) an existing volatile asset into its stable
    and unstable components.
    These components can be merged back (as in nuclear fusion) into the original asset or
    transmuted into each other (as in nuclear beta decays).
    The stable component is a senior claim on a reserve of the volatile asset,
    and the unstable component is a junior, leveraged claim that absorbs the reserve's volatility.
    We explain how the protocol allocates volatility between the two components, characterize
    the states in which the stable component remains pegged, and state the assumptions of our analysis explicitly.
    Under these assumptions, various stability theorems are proven and their proofs are formally verified using
    the interactive proof assistant \emph{Rocq}. Finally, the protocol is compared with related stablecoin designs and with structured finance.
\end{abstract}

\section{Introduction}
\label{sec:introduction}

For cryptocurrencies to actually be proper currencies, they need to perform the functions of money well. They
must be capable of serving as a medium of exchange, unit of account and store of value. All these functions require stability
of their value relative to the goods and services for which one might use them.
However, traditional cryptocurrencies, such as BTC, have been plagued by volatility, since their monetary policies are rigid
and unable to cope with fluctuations in demand. To address this volatility problem, the concept of \emph{stablecoin} has arisen.
Stablecoins aim to have a stable value in relation to another asset, typically (but not necessarily) a fiat currency, such as the USD.

The most popular stablecoins by market cap are fiat-backed: they are backed by roughly the same asset as the asset that their price is pegged to.
For example, USD stablecoins (such as USDT and USDC) are backed by USD in a bank account or low-risk USD-denominated bonds.
Some, but not necessarily all, holders of such stablecoins have a right to redeem their stablecoins for actual USD in their bank accounts.
Such fiat-backed stablecoins, however, need to be centrally managed by entities whose reserves are opaque and whose business models rely
on the interest rate of the bonds in which they invest the reserves and thus depend on the very inflation of the supply of fiat currencies
that was a major motivating factor for the invention and pursuit of cryptocurrencies. Furthermore, because their profit increases
almost linearly with the amount of reserves controlled by these entities but their costs do not, there is a tendency for the entities issuing fiat-backed stablecoins
with large market caps to outcompete entities issuing fiat-backed stablecoins with small market caps. This leads to further centralization
of the control of vast amounts of fiat currency reserves. This, and the financial risks that it entails, should be concerning not only
to those who are philosophically aligned with the decentralization principles of cryptocurrencies, but also for regulators who care about financial and economic stability.

In the past decade, although they are currently not as popular as centralized fiat-backed stablecoins,
many decentralized stablecoin protocols have been proposed, implemented, deployed and used.
They can be classified in a few different categories~\cite{StablecoinEncyclopediaArticle}, such as: seigniorage-based~\cite{SeigniorageShares} (e.g. Terra), crypto-collaterized (e.g. DAI~\cite{DAI}) and crypto-backed (e.g. Djed~\cite{DjedICBC2023,DjedEprint}).
While seigniorage-based stablecoin protocols have proven to be fatally flawed with the collapse of Terra, crypto-collateralized and crypto-backed stablecoins have
proven to be able to maintain their stability despite severe shocks in the price of their collateral and reserve assets.

Crypto-backed stablecoins, for instance, function similarly to fiat-backed stablecoins in the sense that the stablecoin holder also has a right of redemption.
But the stablecoins can be redeemed not for the fiat currency to which the stablecoin is pegged, but for an amount of a cryptocurrency held by a smart contract
as a reserve asset. Since cryptocurrencies are volatile, the reserve ratio is kept at levels significantly higher than 100\%, so that full-value
redemption remains possible even after significant drops in the price of the reserve asset.

The \name stablecoin protocol belongs to an entirely new category of stablecoin protocols. Unlike crypto-backed stablecoins,
which issue a new currency that is backed by a cryptocurrency, \name allows users to take the existing cryptocurrency
and split it into two sub-assets:
one of them is stable w.r.t. a target peg asset and the other one is even more volatile than the base cryptocurrency.

Why is one sub-asset stable while the other is more volatile than the base cryptocurrency?
The reason lies in how the two sub-assets share the base tokens that have been split, which \name keeps in a \emph{reserve}.
As long as the reserve is sufficiently large, each unit of the stable sub-asset is entitled to a fixed value in terms of the peg asset
(e.g. 1 USD), while the volatile sub-asset is entitled to whatever remains of the reserve
after the entitlement of the stable sub-asset has been subtracted. Consequently, every change in the value of the reserve,
measured in the peg asset, is absorbed entirely by the volatile sub-asset.
For example, suppose that the reserve is worth 300 USD, that the stable sub-asset is entitled to 200 USD of it,
and that the volatile sub-asset is therefore entitled to the remaining 100 USD. If the price of the base token falls by 10\%,
the reserve becomes worth 270 USD; the stable sub-asset is still entitled to 200 USD, whereas the volatile sub-asset is now entitled
to only 70 USD, a fall of 30\%. Conversely, if the price of the base token rises by 10\%, the value of the volatile sub-asset rises by 30\%.
In this example, measured in the peg asset, the stable sub-asset does not move at all, the base token moves by 10\%
and the volatile sub-asset moves by 30\%: the volatile sub-asset is three times as volatile as the base token,
whereas the stable sub-asset is not volatile at all. Section~\ref{sec:Protocol} makes this intuition precise.

In the language of corporate finance~\cite{Merton74}, the reserve plays the role of the assets of a firm,
the stable sub-asset plays the role of the firm's debt, which is a senior claim on the assets,
and the volatile sub-asset plays the role of the firm's equity, which is a junior, residual claim on the assets.
Since the claims of the two sub-assets always add up to the whole reserve, \name neither creates nor destroys value,
and it does not reduce the volatility of the reserve as a whole. Instead, it \emph{allocates} this volatility
between the two sub-assets: users who want stability hold the stable sub-asset, while users who want leveraged
exposure to the base token hold the volatile sub-asset and thereby bear the volatility from which
the holders of the stable sub-asset are shielded. Section~\ref{sec:RelatedWork} compares this structure with
tranching in structured finance, including collateralized debt obligations (CDOs).

This splitting mechanism is inspired\footnote{The analogy with nuclear physics serves as an inspiration.
    However, like most analogies, it is not perfect. In nature, for instance, fission breaks some unstable atoms (e.g. Uranium-235) into other atoms
    (e.g. Barium-141 and Krypton-92) and only a few free neutrons. In the Gluon Protocol,
    on the other hand, fission breaks an asset completely into free ``neutrons'' and ``protons''.
    A deep understanding of nuclear physics is not necessary to understand the Gluon protocol.} by the nuclear physics reaction of \emph{fission}.
Taking this physics analogy further, \name allows users to merge the two sub-assets back together to obtain the original cryptocurrency,
similarly to nuclear \emph{fusion}; and one sub-asset may be transmuted into the other, similarly to nuclear \emph{beta decays} of
protons to neutrons and neutrons to protons.

The \name protocol can also be seen as a dual of liquidity pools. Whereas in a liquidity pool, one deposits two assets into a pool
and obtains an LP token that represents a share of the pool, in \name one deposits the base cryptocurrency and receives two (sub-)assets
that represent a share of the pool. Redeeming the LP token gives the user an amount of the two assets back.
Likewise, conversely, by fusing the two (sub-)assets the user gets an amount of base cryptocurrency back.

As in the case of liquidity pools, which have mechanisms to discourage large swaps between the two assets,
\name has mechanisms to discourage large beta decays of one sub-asset into the other. Unlike liquidity pools, though,
the amounts of base cryptocurrency represented by each sub-asset depend also on an external oracle.

The main contributions of this paper are:
\begin{itemize}
    \item the precise definition of the \name protocol, together with worked examples and an explanation
          of how it allocates volatility between its two sub-assets (Section~\ref{sec:Protocol});
    \item five stability theorems, with proofs, which state, under explicitly listed assumptions,
          that the stable sub-asset remains within a peg range, that the peg survives crashes of the base token's price
          up to a magnitude that depends on the reserve ratio, that the protocol never becomes insolvent,
          and that the equity per unit of the volatile sub-asset never decreases (Section~\ref{sec:Stability});
    \item the formal verification of these theorems in the interactive proof assistant Rocq~\cite{rocq},
          which uncovered errors in earlier versions of the informal proofs (Section~\ref{sec:FormalVerification});
    \item a comparison with related stablecoin designs and with structured finance (Section~\ref{sec:RelatedWork}).
\end{itemize}

This paper has the following structure. In
Section~\ref{sec:Protocol}, the \name protocol is precisely
described. In Section~\ref{sec:Stability}, the assumptions under which \name's stability is analyzed are stated,
various theorems about \name's stability are mathematically proven, and their interpretation is discussed.
In Section~\ref{sec:FormalVerification},
the formal verification of the proofs of these theorems using the
interactive proof assistant Rocq
is discussed. In Section~\ref{sec:RelatedWork}, \name is compared with the Djed Stablecoin Protocol,
with structured finance and with other forms of private money.
In Section~\ref{sec:Implementations}, current implementations of the protocol are described.
Section~\ref{sec:Conclusion} concludes and discusses future work.

\section{Protocol Definitions}
\label{sec:Protocol}

\newcommand{\asset}{\Yinyang\xspace}
\newcommand{\n}{\circ} 
\newcommand{\p}{\bullet} 
\newcommand{\Pnt}{P^{*}_{\scriptscriptstyle \mathit{\n}}}
\newcommand{\Pn}{P_{\scriptscriptstyle \mathit{\n}}}
\newcommand{\Pp}{P_{\scriptscriptstyle \mathit{\p}}}
\newcommand{\Pb}{P_{\scriptscriptstyle \mathit{\asset}}}
\newcommand{\Pbt}{P^{*}_{\scriptscriptstyle \mathit{\asset}}}

\newcommand{\Sn}{S_{\scriptscriptstyle \mathit{\n}}}
\newcommand{\Sp}{S_{\scriptscriptstyle \mathit{\p}}}

\newcommand{\fee}{\Phi}
\newcommand{\feeFusion}{\fee_{\uparrow}}
\newcommand{\feeFission}{\fee_{\downarrow}}
\newcommand{\feeBeta}{\fee_{\mathit{\beta}}}
\newcommand{\feeBetaPlus}{\varphi_{\beta^{+}}(\tau)}
\newcommand{\feeBetaMinus}{\varphi_{\beta^{-}}(\tau)}
\newcommand{\feeEffective}{\fee(\tau)}
\newcommand{\PnAfterFission}{\Pn^{\downarrow}}
\newcommand{\PnAfterFusion}{\Pn^{\uparrow}}
\newcommand{\PnAfterBetaPlus}{\Pn^{+}}
\newcommand{\PnAfterBetaMinus}{\Pn^{-}}
\newcommand{\PpAfterFission}{\Pp^{\downarrow}}
\newcommand{\PpAfterFusion}{\Pp^{\uparrow}}
\newcommand{\PpAfterBetaPlus}{\Pp^{+}}
\newcommand{\PpAfterBetaMinus}{\Pp^{-}}
\newcommand{\SnAfterBetaMinus}{\Sn^{-}}
\newcommand{\SnAfterBetaPlus}{\Sn^{+}}
\newcommand{\SnAfterFission}{\Sn^{\downarrow}}
\newcommand{\SnAfterFusion}{\Sn^{\uparrow}}
\newcommand{\SpAfterBetaMinus}{\Sp^{-}}
\newcommand{\SpAfterBetaPlus}{\Sp^{+}}
\newcommand{\SpAfterFission}{\Sp^{\downarrow}}
\newcommand{\SpAfterFusion}{\Sp^{\uparrow}}
\newcommand{\RAfterBetaMinus}{R^{-}}
\newcommand{\RAfterBetaPlus}{R^{+}}
\newcommand{\RAfterFission}{R^{\downarrow}}
\newcommand{\RAfterFusion}{R^{\uparrow}}
\newcommand{\qAfterBetaPlus}{q^{+}}
\newcommand{\qAfterBetaMinus}{q^{-}}
\newcommand{\qAfterFission}{q^{\downarrow}}
\newcommand{\qAfterFusion}{q^{\uparrow}}
\newcommand{\betaPlus}{\beta^{+}}
\newcommand{\betaMinus}{\beta^{-}}
\newcommand{\fusion}{F^{\uparrow}}
\newcommand{\fission}{F^{\downarrow}}
\newcommand{\qStar}{q^{*}}

\newcommand{\PtSC}{P^t_{\scriptscriptstyle \mathit{SC}}}
\newcommand{\PSC}{P_{\scriptscriptstyle \mathit{SC}}}
\newcommand{\PtRC}{P^t_{\scriptscriptstyle \mathit{RC}}}
\newcommand{\PbRC}{P^b_{\scriptscriptstyle \mathit{RC}}}
\newcommand{\PbRCmin}{P^{\mathit{min}}_{\scriptscriptstyle \mathit{RC}}}
\newcommand{\exch}{\mathit{X^{\scriptscriptstyle PC}_{\scriptscriptstyle BC}}}
\newcommand{\NSC}{N_{\scriptscriptstyle \mathit{SC}}}
\newcommand{\NRC}{N_{\scriptscriptstyle \mathit{RC}}}
\newcommand{\rmin}{r_{\mathit{min}}}
\newcommand{\rmax}{r_{\mathit{max}}}


The essence of \name is that, analogously to how an
atom's nucleus is composed of protons and neutrons (known collectively as nucleons),
a \emph{base token}, denoted by \asset, is composed of two sub-assets (named collectively as \emph{tokeons}):

\begin{itemize}
    \item[$\n$:] \emph{stable tokeons} or \emph{neutrons}, whose price is kept stable relative to a target price (e.g. a fiat currency or commodity).
    \item[$\p$:] \emph{volatile tokeons} or \emph{protons}, whose price is more volatile than the base token's.
\end{itemize}

The protocol defines the rules of an autonomous \emph{reactor} capable of four reactions:

\begin{enumerate}
    \item \textbf{Fission} The user sends base tokens to the reactor and receives neutrons and protons.
    \item \textbf{Fusion} The user sends neutrons and protons to the reactor and receives base tokens.
    \item \textbf{Beta decay $\beta^+$ ($\p \Rightarrow \n$):} The user sends protons to the reactor and receives neutrons.
    \item \textbf{Beta decay $\beta^-$ ($\n \Rightarrow \p$):} The user sends neutrons to the reactor and receives protons.
\end{enumerate}

The reactor's state is a triple $(R, \Sn, \Sp)$ where:
\begin{itemize}
    \item $R$ is the number of base tokens that are currently fissioned,
          also called the \emph{reserve},
    \item $\Sn$ is the number of neutrons in circulation,
    \item $\Sp$ is the number of protons in circulation.
\end{itemize}

As defined precisely below, a fraction $q$ of the reserve, called the \emph{fusion ratio}, backs the neutrons,
and the remaining fraction $1 - q$ backs the protons.
Figure~\ref{fig:Reactor} depicts the reserve as a balance sheet and shows how each of the four reactions changes it.

\newcommand{\reservebar}[3]{%
    \fill[blue!20] (#1,0) rectangle ++(0.8,#2);
    \fill[red!20] (#1,#2) rectangle ++(0.8,#3);
    \draw (#1,0) rectangle ++(0.8,{#2+#3});
    \draw (#1,#2) -- ++(0.8,0);
}
\newcommand{\reactionpanel}[7]{%
    \begin{scope}[shift={(#1,#2)}]
        \reservebar{0}{1.5}{1.0}
        \reservebar{1.7}{#3}{#4}
        \draw[-{Stealth[length=2mm]}, thick] (0.95,1.25) -- (1.55,1.25);
        \node[font=\footnotesize] at (0.4,-0.25) {before};
        \node[font=\footnotesize] at (2.1,-0.25) {after};
        \node[font=\small\bfseries, anchor=west] at (2.75,2.2) {#5};
        \node[font=\footnotesize, anchor=west, align=left] at (2.75,1.4) {#6};
        \node[font=\footnotesize, anchor=west, align=left] at (2.75,0.5) {#7};
    \end{scope}
}

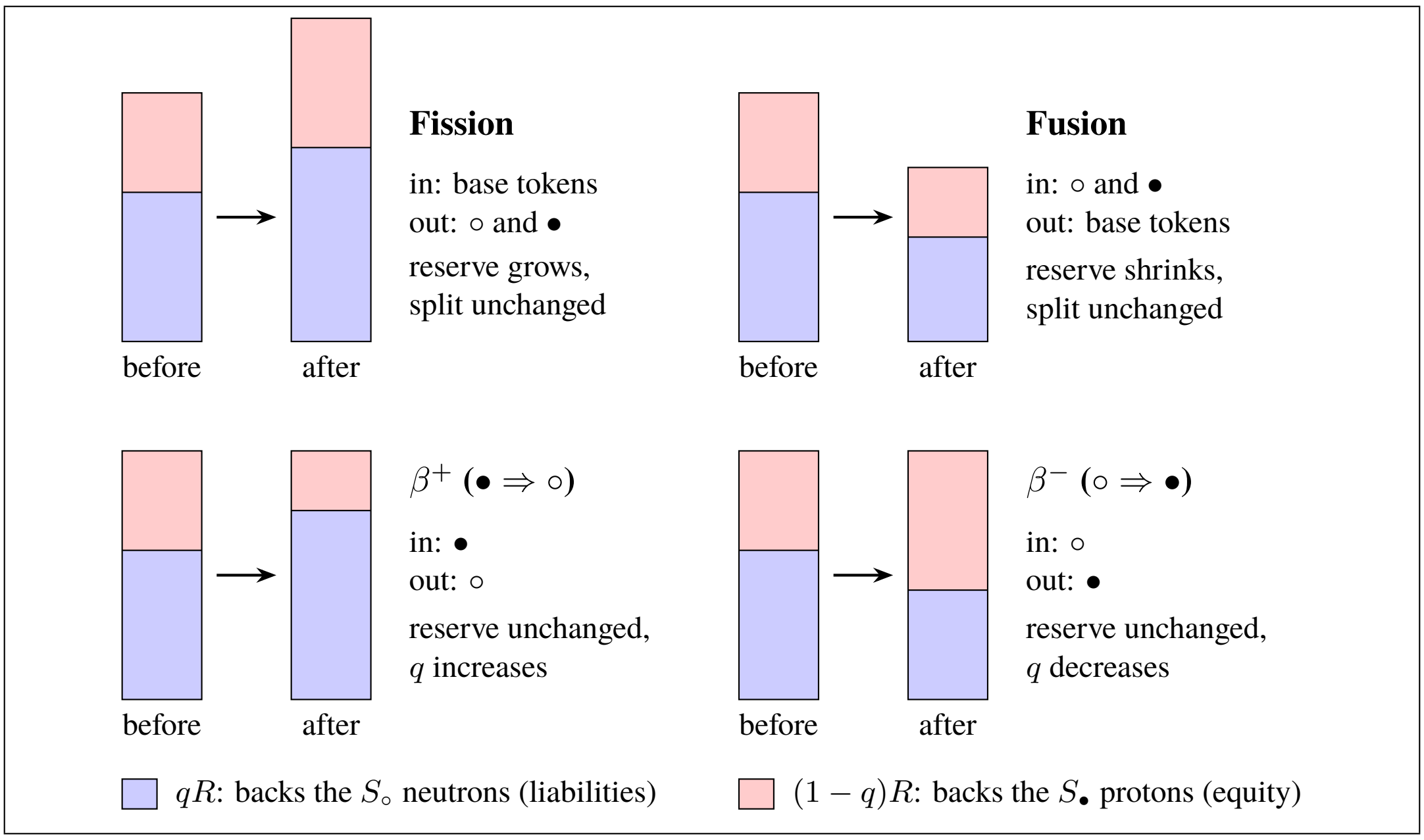
\begin{figure}[htbp]
    \centering
    \begin{tikzpicture}
        \reactionpanel{0}{3.6}{1.95}{1.3}{Fission}{in: base tokens\\out: $\n$ and $\p$}{reserve grows,\\split unchanged}
        \reactionpanel{6.2}{3.6}{1.05}{0.7}{Fusion}{in: $\n$ and $\p$\\out: base tokens}{reserve shrinks,\\split unchanged}
        \reactionpanel{0}{0}{1.9}{0.6}{$\beta^+$ ($\p \Rightarrow \n$)}{in: $\p$\\out: $\n$}{reserve unchanged,\\$q$ increases}
        \reactionpanel{6.2}{0}{1.1}{1.4}{$\beta^-$ ($\n \Rightarrow \p$)}{in: $\n$\\out: $\p$}{reserve unchanged,\\$q$ decreases}
        \fill[blue!20] (0,-1.1) rectangle ++(0.35,0.3); \draw (0,-1.1) rectangle ++(0.35,0.3);
        \node[font=\footnotesize, anchor=west] at (0.4,-0.95) {$qR$: backs the $\Sn$ neutrons (liabilities)};
        \fill[red!20] (6.2,-1.1) rectangle ++(0.35,0.3); \draw (6.2,-1.1) rectangle ++(0.35,0.3);
        \node[font=\footnotesize, anchor=west] at (6.6,-0.95) {$(1-q)R$: backs the $\Sp$ protons (equity)};
    \end{tikzpicture}
    \caption{The reserve as a balance sheet, and the effect of the four reactions while the target price is constant.
        The height of each bar represents the reserve $R$. Its lower part ($qR$) backs the neutrons
        and its upper part ($(1-q)R$) backs the protons.
        Fission and fusion change the size of the reserve but, apart from the effect of their fees, not how it is split.
        Beta decays change how the reserve is split but not its size.
        The resulting changes in the fusion ratio $q$ are what shifts volatility between neutron holders and proton holders.}
    \label{fig:Reactor}
\end{figure}

In order to determine the quantities involved in each reaction, the
protocol is parametrized by the following values, which are set at
the time of deployment and never changed.

\begin{itemize}
    \item[$q^*$:]

        Upper bound for the fusion ratio (defined below). The reasons for this upper bound are explained after the definition of the fusion ratio.

        \textbf{Constraint:} $0 < q^* < 1$

    \item[$\feeFission$:]

        Intuitively denotes the intrinsic cost for a \emph{fission}.

        \textbf{Constraint:} $0 < \feeFission < 1$

    \item[$\feeFusion$:]

        Intuitively denotes the intrinsic cost for a \emph{fusion}.

        \textbf{Constraint:} $0 < \feeFusion < 1$

    \item[$T$:]

        A fixed length of time. The cost of a beta decay takes into account the net volume of beta decays
        performed within the most recent time window of this length.

    \item[$\feeBeta^x$]

        ($x \in \{0, 1\}$): intercept ($x = 0$) and slope ($x = 1$) of the fee of a beta decay,
        which is a linear function of the net volume of beta decays performed within the most recent time window of length $T$,
        relative to the reserve (see Section~\ref{sec:BetaDecayFees}).

        \textbf{Constraints:} $0 < \feeBeta^x \le 1$.
\end{itemize}

Besides the constant parameters, the protocol also depends on
a variable \emph{target price} for neutrons, denoted $\Pnt$ and assumed to be given
by an independent external oracle.

The \emph{fusion ratio} determines what fraction of the reserve is backing neutrons.
The \emph{neutron price} is that amount of reserve per neutron, and the \emph{proton price}
is the amount of reserve per proton. These three important notions are defined by the following equations.

\begin{itemize}
    \item  \textbf{Fusion ratio}
          \begin{equation*}
              q(R, \Sn) = \mathit{min}\left(q^*,\frac{\Sn \Pnt}{R}\right)
          \end{equation*}

    \item \textbf{Neutron price}
          \begin{equation*}
              \Pn(R, \Sn) = \frac{q(R, \Sn) R}{\Sn}
          \end{equation*}

    \item \textbf{Proton price}
          \begin{equation*}
              \Pp(R, \Sn, \Sp) = \frac{(1 - q(R, \Sn)) R}{\Sp}
          \end{equation*}
\end{itemize}

The upper bound $\qStar$ on the fusion ratio deserves an explanation.
Without it, the fusion ratio would be $\Sn\Pnt/R$, which is the fraction of the reserve needed to give every neutron its target price.
This fraction is not under the protocol's control: it depends on the target price $\Pnt$, which is given by an external oracle,
and it rises when the price of base tokens w.r.t. the peg asset falls. Therefore, no choice of initial state can guarantee that it remains
below 1: a sufficiently severe crash of the price of base tokens makes $\Sn\Pnt$ larger than $R$.
If the fusion ratio were allowed to reach or exceed 1, the proton price $\Pp = (1-q)R/\Sp$ would become zero or negative, and
the beta decay $\beta^-$, which converts neutrons into protons at a rate proportional to $q/(1-q)$ (Table~\ref{tbl:user_actions2}),
would no longer be well defined.
Capping the fusion ratio at $\qStar < 1$ guarantees that protons are always entitled to a positive fraction $1 - q \ge 1 - \qStar$
of the reserve, that all four reactions are well defined in every state, and that the reactor never becomes insolvent (Theorem~\ref{theorem:NoInsolvency}).
When the cap binds, neutrons are no longer worth their target price. Instead, all neutron holders share the fraction $\qStar$ of the reserve equally:
each neutron is worth $\qStar R / \Sn < \Pnt$.
Importantly, the cap does not prohibit any reaction. Unlike in Djed~\cite{DjedICBC2023}, where some actions are forbidden when the reserve ratio
is outside a given range (see Section~\ref{sec:RelatedWork}), all four reactions remain available to all users in all states,
and neutron and proton holders can always redeem their tokeons for base tokens.
The choice of $\qStar$ is a trade-off. A higher $\qStar$ allows the peg to survive larger crashes of the price of base tokens
(Theorem~\ref{theorem:MarketCrashes}). On the other hand, it also allows protons to be entitled to a smaller fraction of the reserve,
and, consequently, to reach a higher leverage (as explained below) and a price closer to zero.

These price equations make precise the intuition given in the introduction
about why neutrons are stable and protons are more volatile than both neutrons and base tokens.
As long as $\Sn\Pnt/R \le \qStar$, the fusion ratio is $q = \Sn\Pnt/R$ and, therefore, $\Pn = \Pnt$:
neutrons are always worth their target price, regardless of the price of base tokens.
The proton price, on the other hand, is $\Pp = (R - \Sn\Pnt)/\Sp$ base tokens:
protons are entitled to what remains of the reserve after the neutrons' entitlement has been subtracted.
Consider, for instance, a state where $q = 2/3$ and assume $\qStar = 0.99$.
If the price of base tokens w.r.t. the peg asset doubles (i.e. $\Pnt$ falls by 50\%),
then $q$ falls to $1/3$ and the portion of the reserve backing protons grows from $R/3$ to $2R/3$.
Hence, the proton price doubles when measured in base tokens,
and it is multiplied by four when measured in the peg asset, whereas the neutron price,
measured in the peg asset, does not change at all.
Conversely, if the price of base tokens w.r.t. the peg asset falls, the fall of the proton price is amplified.
For small price changes, a change of 1\% in the price of base tokens w.r.t. the peg asset causes
a change of approximately $\frac{1}{1-q}$\% in the price of protons measured in the peg asset
and of approximately $\frac{q}{1-q}$\% in the price of protons measured in base tokens.\footnote{Let
$y = 1/\Pnt$ be the price of one base token in the peg asset. Then the proton price in base tokens is
$\Pp = (R - \Sn/y)/\Sp$, and the elasticity of $\Pp$ w.r.t. $y$ is $\frac{\partial \Pp}{\partial y}\frac{y}{\Pp} = \frac{\Sn/y}{R - \Sn/y} = \frac{q}{1-q}$.
The proton price in the peg asset is $y\Pp$, whose elasticity w.r.t. $y$ is $1 + \frac{q}{1-q} = \frac{1}{1-q}$.}
At $q = 2/3$, for example, these are 3\% and 2\%, respectively.
In this sense, protons are \emph{leveraged}: at $q = 2/3$, protons have a $3\times$ leverage w.r.t. the peg asset
(equivalently, a $2\times$ leverage w.r.t. base tokens), whereas neutrons have no exposure to the price of base tokens at all.
The higher the fusion ratio $q$, the higher the leverage of protons.
When the fusion ratio reaches its upper bound $\qStar$, however, the situation changes, as discussed in Section~\ref{sec:PegRegions}.

\subsection{Pegged and Depegged States}
\label{sec:PegRegions}

Because of the minimum in the definition of the fusion ratio, the reactor's states are divided into two regions,
in which neutrons and protons behave very differently:

\begin{itemize}
    \item \textbf{Pegged state} ($\Sn\Pnt/R \le \qStar$): the fusion ratio is $q = \Sn\Pnt/R$, and
          \[
              \Pn = \Pnt \qquad \text{and} \qquad \Pp = \frac{R - \Sn\Pnt}{\Sp}.
          \]
          Neutrons are worth exactly their target price, while protons absorb all changes in the value of the reserve
          and are leveraged, as explained above.

    \item \textbf{Depegged state} ($\Sn\Pnt/R > \qStar$): the fusion ratio is $q = \qStar$, and
          \[
              \Pn = \frac{\qStar R}{\Sn} < \Pnt \qquad \text{and} \qquad \Pp = \frac{(1-\qStar) R}{\Sp}.
          \]
          Neutrons and protons are entitled to fixed fractions of the reserve. Consequently, their prices in base tokens
          do not change when the price of base tokens changes, and their prices measured in the peg asset move
          in proportion to the price of base tokens: neutrons lose their peg, protons lose their leverage,
          and both become exactly as volatile as base tokens.
\end{itemize}

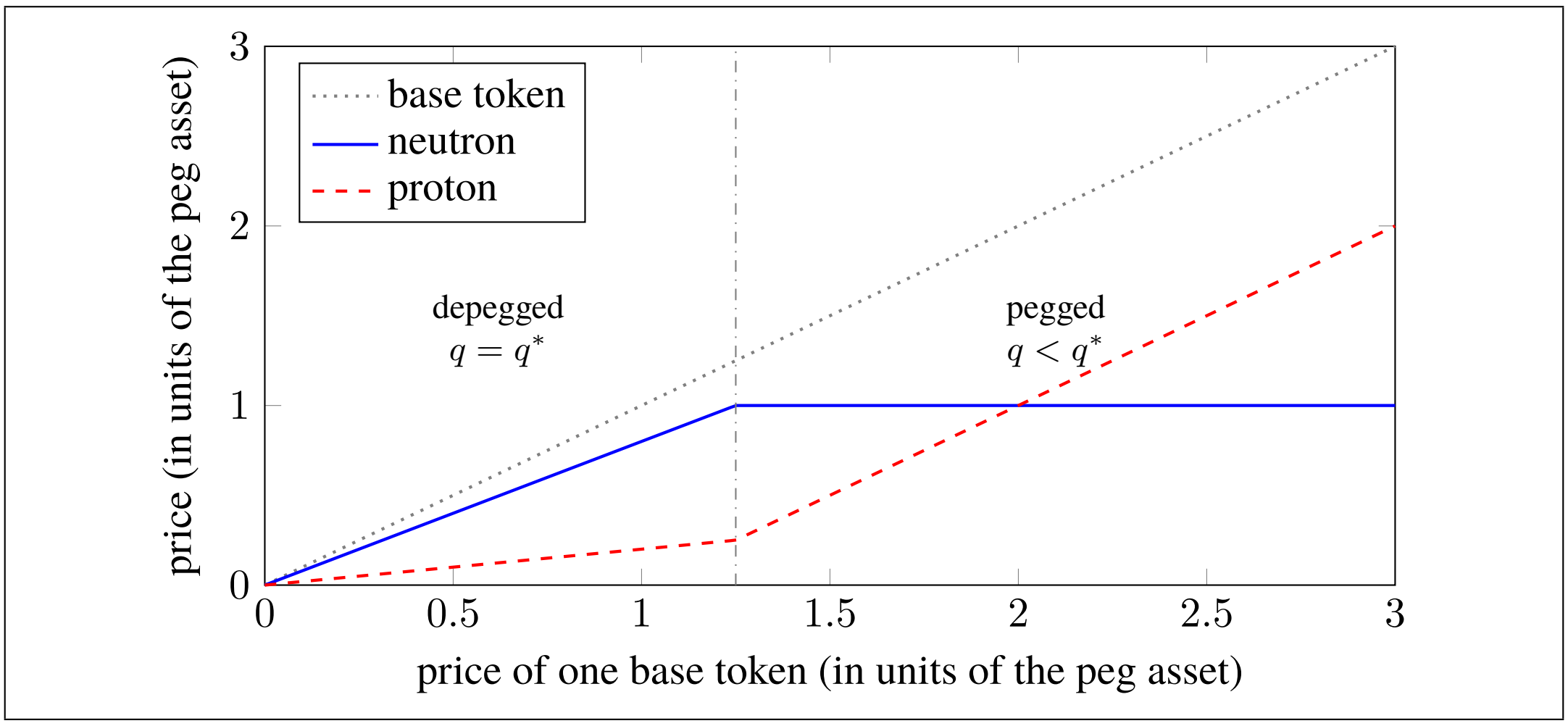
\begin{figure}[htbp]
    \centering
    \begin{tikzpicture}
        \begin{axis}[
                width=0.85\linewidth, height=6.5cm,
                xmin=0, xmax=3, ymin=0, ymax=3,
                xlabel={price of one base token (in units of the peg asset)},
                ylabel={price (in units of the peg asset)},
                legend pos=north west, legend cell align=left,
                every axis plot/.append style={thick, samples=200, domain=0:3},
                clip=false
            ]
            \addplot[gray, dotted] {x};
            \addlegendentry{base token}
            \addplot[blue] {min(0.8*x, 1)};
            \addlegendentry{neutron}
            \addplot[red, dashed] {x - min(0.8*x, 1)};
            \addlegendentry{proton}
            \draw[black!50, dashdotted] (axis cs:1.25,0) -- (axis cs:1.25,3);
            \node[anchor=north, font=\footnotesize, align=center] at (axis cs:0.62,1.7) {depegged\\$q = \qStar$};
            \node[anchor=north, font=\footnotesize, align=center] at (axis cs:2.1,1.7) {pegged\\$q < \qStar$};
        \end{axis}
    \end{tikzpicture}
    \caption{Prices of base tokens, neutrons and protons, measured in the peg asset, as functions of the price of base tokens,
        for a reactor with $R = \Sn = \Sp = 100$, a target price of 1 unit of the peg asset per neutron, and $\qStar = 0.8$.
        To the right of the dash-dotted line, the reactor is in the pegged state: the neutron price is constant
        and the proton price changes faster, in relative terms, than the price of base tokens (e.g. when the price of base tokens doubles from 1.5 to 3,
        the proton price quadruples from 0.5 to 2). To the left of the dash-dotted line, the reactor is in the depegged state:
        neutrons and protons are worth fixed fractions ($\qStar$ and $1 - \qStar$) of the reserve,
        and their prices are proportional to the price of base tokens.}
    \label{fig:PegRegions}
\end{figure}

Figure~\ref{fig:PegRegions} illustrates the two regions. The transition between them is abrupt:
the prices of neutrons and protons, as functions of the price of base tokens, have a kink at the boundary.
Accordingly, the stability properties proven in Section~\ref{sec:Stability} have different domains of validity.
Theorems~\ref{theorem:UpperBound}, \ref{theorem:LowerBound} and~\ref{theorem:MarketCrashes} concern the pegged state
(strictly inside it, i.e. $\Sn\Pnt/R < \qStar$).
Theorem~\ref{theorem:NoInsolvency} holds in all states.
Theorem~\ref{theorem:MonotonicEquityIncrease} holds in all states, except for $\beta^-$ decays performed in the depegged state.

Note that the depegged state is not a failure state of the protocol: all four reactions remain available and the reactor remains solvent.
The reactor returns to the pegged state when the price of base tokens w.r.t. the peg asset recovers
or when users perform reactions that decrease $\Sn\Pnt/R$. A $\beta^-$ decreases $\Sn\Pnt/R$ by converting neutrons into protons,
while fission and fusion decrease it slightly, because their fees remain in the reserve.
Only $\beta^+$ increases $\Sn\Pnt/R$.

\subsection{Beta decay fees}
\label{sec:BetaDecayFees}

At a given time $\tau$, the beta decay fees for $\beta^+$ ($\p
    \Rightarrow \n$) and $\beta^-$ ($\n \Rightarrow \p$) are, respectively:
\begin{align*}
    \varphi_{\beta^{+}}(\tau) & = \min \left\{1,\feeBeta^0 + \feeBeta^1 \frac{\max\{\Delta(\tau), 0 \} }{{R}}\right\} \\
    \varphi_{\beta^{-}}(\tau) & = \min\left\{1,\feeBeta^0 + \feeBeta^1 \frac{\max\{-\Delta(\tau), 0 \} }{{R}}\right\}
\end{align*}

$\Delta(\tau)$ is defined as:
\begin{equation*}
    \Delta(\tau) = \sum_{r \in \chi_{+}(\tau)} \nu(r) - \sum_{r \in \chi_{-}(\tau)} \nu(r)
\end{equation*}

Where $\chi_{+}(\tau)$ and $\chi_{-}(\tau)$ are the sets of beta
decays $\beta^+$ and $\beta^-$, respectively, performed in the time window $(\tau -
    T, \tau]$, including the beta decay being performed at time $\tau$ (whose volume, therefore, also contributes to its own fee), and $\nu(r)$ is the volume, measured in base tokens, of a beta decay
reaction $r$. The volume of a $\beta^+$ reaction $r^+$ is defined as
$\nu(r^+) = \Pp n_{\p}$, where $\Pp$ is the current proton price and
$n_{\p}$ is the amount of protons being converted to neutrons.
Analogously, the volume of a $\beta^-$ reaction $r^-$ is $\nu(r^-) =
    \Pn n_{\n}$. In other words, $\Delta(\tau)$ is the balance of beta decay
reactions in the time window up to $\tau$.

Note in particular that, if the balance is positive, that is, there
was a bigger volume of $\beta^+$ decays than $\beta^-$ decays, then
the fee $\varphi_{\beta^-}$ is $\feeBeta^0$, while the fee
$\varphi_{\beta^+}$ for the dual reaction is higher.  The use of
\emph{max} ensures that the fee is never negative.

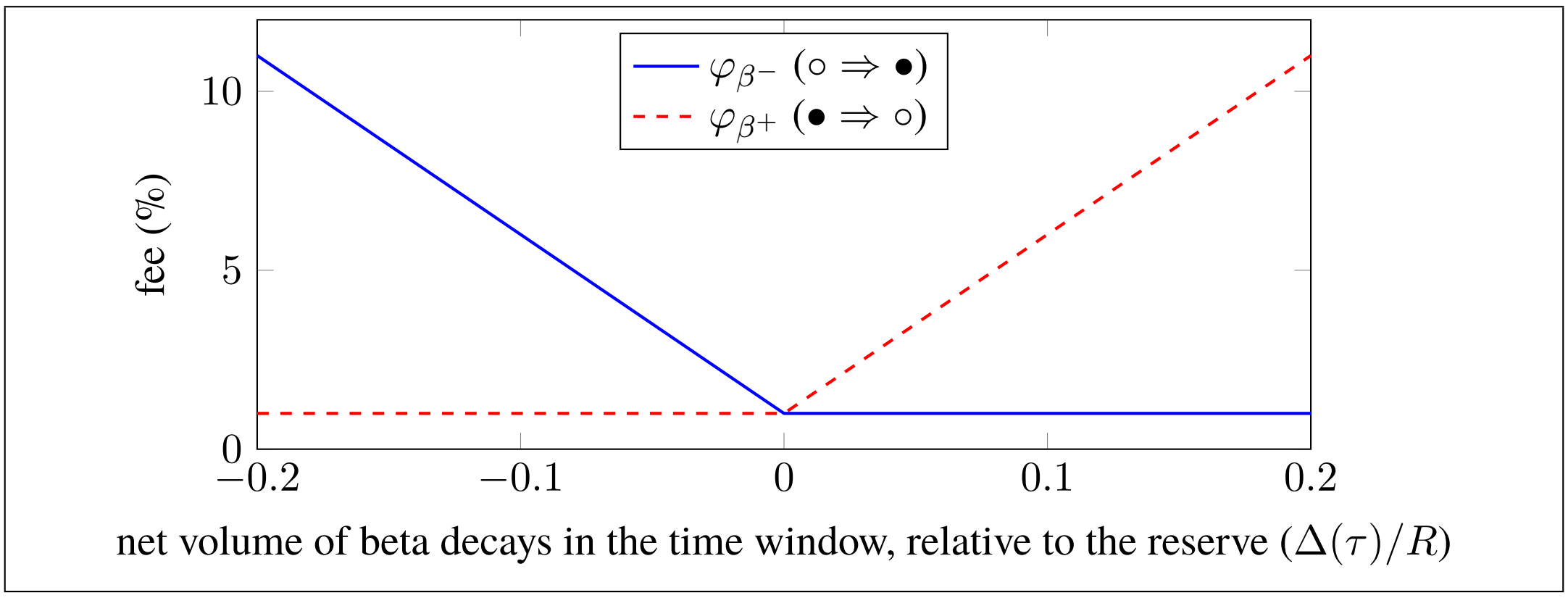
\begin{figure}[htbp]
    \centering
    \begin{tikzpicture}
        \begin{axis}[
                width=0.8\linewidth, height=5.5cm,
                xmin=-0.2, xmax=0.2, ymin=0, ymax=12,
                xlabel={net volume of beta decays in the time window, relative to the reserve ($\Delta(\tau)/R$)},
                ylabel={fee (\%)},
                legend style={at={(0.5,0.97)}, anchor=north}, legend cell align=left,
                xtick={-0.2,-0.1,0,0.1,0.2},
                xticklabel style={/pgf/number format/fixed},
                every axis plot/.append style={thick, samples=101, domain=-0.2:0.2}
            ]
            \addplot[blue] {1 + 50*max(-x,0)};
            \addlegendentry{$\varphi_{\beta^-}$ ($\n \Rightarrow \p$)}
            \addplot[red, dashed] {1 + 50*max(x,0)};
            \addlegendentry{$\varphi_{\beta^+}$ ($\p \Rightarrow \n$)}
        \end{axis}
    \end{tikzpicture}
    \caption{Beta decay fees as functions of the net volume of beta decays in the current time window,
        for $\feeBeta^0 = 1\%$ and $\feeBeta^1 = 0.5$.
        A positive net volume means that more volume has been converted from protons into neutrons than vice-versa.
        In that case, a further $\beta^+$ pays an extra fee, whereas a $\beta^-$, which partially undoes the recent conversions, pays only the base fee $\feeBeta^0$.}
    \label{fig:BetaDecayFees}
\end{figure}

\paragraph{Intuition.} Beta decays are the reactions that shift volatility between neutron holders and proton holders.
While the target price is constant, fission and fusion change $R$, $\Sn$ and $\Sp$ in the same proportions
(Table~\ref{tbl:user_actions2}) and, thus, leave the fusion ratio $q$ unchanged, apart from a slight decrease due to their fees.
A $\beta^+$, on the other hand, increases $\Sn$ without changing $R$ and, thus, increases $q$; and a $\beta^-$ decreases $\Sn$ and, thus, decreases $q$.
Since the leverage of protons increases with $q$ (as explained above), a $\beta^+$ makes the remaining protons more leveraged and moves
the reactor closer to the depegged state, while a $\beta^-$ makes the remaining protons less leveraged and moves the reactor away from the depegged state.
The beta decay fees regulate how fast such shifts can happen.
Every beta decay pays at least the fee $\feeBeta^0$. In addition, when the recent net volume of beta decays in one direction
is large relative to the reserve, further beta decays in the same direction pay an extra fee, proportional (with factor $\feeBeta^1$) to that net volume,
whereas beta decays in the opposite direction, which partially undo the recent shift, pay only $\feeBeta^0$
(Figure~\ref{fig:BetaDecayFees}).
As the time window moves forward and old beta decays leave the window, the extra fee decreases again.
This has two purposes. First, it discourages large and sudden shifts of volatility between neutron holders and proton holders.
Second, and most importantly, it protects the reactor against users who would exploit inaccuracies of the oracle
(see Section~\ref{sec:Oracle}): since beta decays are the only reactions whose outputs depend on the target price,
exploiting an inaccurate target price requires beta decays in the direction that profits from the inaccuracy,
and the fee for such beta decays increases with their volume.
The fees paid in beta decays remain in the reserve and benefit proton holders (Theorem~\ref{theorem:MonotonicEquityIncrease}).
Section~\ref{sec:Example} illustrates the fees with a worked example.

\subsection{Reactions}

The inputs (tokens or tokeons that the users provide) and outputs
(tokens or tokeons that the user receives) of \name's reactions are
defined in Tables~\ref{tbl:user_actions1}, \ref{tbl:user_actions2}
and \ref{tbl:user_actions3}.  These three tables are mathematically
equivalent. One can be transformed into the other two by expanding
definitions and performing algebraic simplifications. The three
tables are shown here for convenience, since some of these equations
are easier to implement than others, depending on the implementation
approach taken, and also for the sake of providing additional
insight into the protocol's behavior. For instance,
Tables~\ref{tbl:user_actions2} and~\ref{tbl:user_actions3} make it clear
that fission and fusion do not depend on the target price.

{\def\arraystretch{2}
\begin{table}[htbp]
    \begin{center}
        \caption{\name's Reactions (v1)}
        \label{tbl:user_actions1}
        \begin{tabular}{|l|l|l|}
            \hline
            \textbf{Reaction} & \textbf{Inputs}                                   & \textbf{Outputs}                                                    \\
            \hline
            \hline
            Fission           & $m$ \asset                                        & $\frac{m (1 - q(R, \Sn)) (1 - \feeFission)}{\Pp(R, \Sn, \Sp)}$ $\p$ \\
                              &                                                   & $\frac{m \ q(R, \Sn) (1 - \feeFission)}{\Pn(R, \Sn)}$ $\n$          \\
            \hline
            Fusion            & $\frac{m (1 - q(R, \Sn))}{\Pp(R, \Sn, \Sp)}$ $\p$ & $m (1 - \feeFusion)$ \asset                                         \\
                              & $\frac{m \ q(R, \Sn)}{\Pn(R, \Sn)}$ $\n$          &                                                                     \\
            \hline
            $\beta^+$         & $\frac{m}{\Pp(R, \Sn, \Sp)}$ $\p$                 & $\frac{m (1 - \varphi_{\beta^+}(\tau))}{\Pn(R, \Sn)}$ $\n$          \\
            \hline
            $\beta^-$         & $\frac{m}{\Pn(R, \Sn)}$ $\n$                      & $\frac{m (1 - \varphi_{\beta^-}(\tau))}{\Pp(R, \Sn, \Sp)}$ $\p$     \\
            \hline
        \end{tabular}
    \end{center}
\end{table}

\begin{table}[htbp]
    \begin{center}
        \caption{\name's Reactions (v2)}
        \label{tbl:user_actions2}
        \begin{tabular}{|l|l|l|}
            \hline
            \textbf{Reaction} & \textbf{Inputs}        & \textbf{Outputs}                                                                         \\
            \hline
            \hline
            Fission           & $m$ \asset             & $ m (1 - \feeFission) \frac{\Sp}{R} $ $\p$                                               \\
                              &                        & $m (1 - \feeFission) \frac{\Sn}{R}$ $\n$                                                 \\
            \hline
            Fusion            & $m \frac{\Sp}{R}$ $\p$ & $m (1 - \feeFusion)$ \asset                                                              \\
                              & $m \frac{\Sn}{R}$ $\n$ &                                                                                          \\
            \hline
            $\beta^+$         & $m$ $\p$               & $m (1 - \varphi_{\beta^{+}}(\tau))\frac{(1 - q(R, \Sn))}{q(R, \Sn)}\frac{\Sn}{\Sp}$ $\n$ \\
            \hline
            $\beta^-$         & $m$ $\n$               & $m (1 - \varphi_{\beta^{-}}(\tau))\frac{q(R, \Sn)}{(1 - q(R, \Sn))}\frac{\Sp}{\Sn}$ $\p$ \\
            \hline
        \end{tabular}
    \end{center}
\end{table}

\begin{table}[htbp]
    \begin{center}
        \caption{\name's Reactions (v3)}
        \label{tbl:user_actions3}
        \begin{tabular}{|l|l|l|}
            \hline
            \textbf{Reaction} & \textbf{Inputs}                         & \textbf{Outputs}                                                                         \\
            \hline
            \hline
            Fission           & $m$ \asset                              & $ m (1 - \feeFission) \frac{\Sp}{R} $ $\p$                                               \\
                              &                                         & $m (1 - \feeFission) \frac{\Sn}{R}$ $\n$                                                 \\
            \hline
            Fusion            & $m \frac{\Sp}{R (1 - \feeFusion)}$ $\p$ & $m$ \asset                                                                               \\
                              & $m \frac{\Sn}{R (1 - \feeFusion)}$ $\n$ &                                                                                          \\
            \hline
            $\beta^+$         & $m$ $\p$                                & $m (1 - \varphi_{\beta^{+}}(\tau))\frac{(1 - q(R, \Sn))}{q(R, \Sn)}\frac{\Sn}{\Sp}$ $\n$ \\
            \hline
            $\beta^-$         & $m$ $\n$                                & $m (1 - \varphi_{\beta^{-}}(\tau))\frac{q(R, \Sn)}{(1 - q(R, \Sn))}\frac{\Sp}{\Sn}$ $\p$ \\
            \hline
        \end{tabular}
    \end{center}
\end{table}
}

\subsection{A Worked Example}
\label{sec:Example}

Consider a reactor with parameters $\qStar = 0.9$, $\feeFission = \feeFusion = \feeBeta^0 = 1\%$ and $\feeBeta^1 = 0.5$,
and with initial state $R = 1000$, $\Sn = 500$ and $\Sp = 500$. Suppose that the target price is $\Pnt = 1$
(i.e. one base token is worth one unit of the peg asset) and that no beta decay has been performed in the current time window.
Then $q = 0.5$, $\Pn = 1$ and $\Pp = 1$.
Table~\ref{tbl:ExampleReactions} shows a sequence of reactions, all performed within the same time window and while the target price remains constant,
computed using the equations of Table~\ref{tbl:user_actions2}.

\begin{table}[htbp]
    \begin{center}
        \caption{A sequence of reactions in the worked example (values rounded to two or three decimal places).}
        \label{tbl:ExampleReactions}
        \footnotesize
        \setlength{\tabcolsep}{3.5pt}
        \begin{tabular}{|l|l|l|r|r|r|r|r|r|}
            \hline
            \textbf{Reaction} & \textbf{Inputs} & \textbf{Outputs} & \textbf{Fee} & $R$ & $\Sn$ & $\Sp$ & $q$ & $\Pp$ \\
            \hline
            \hline
            (initial state)   &                 &                    &         & 1000 & 500.00 & 500.00 & 0.500 & 1.000 \\
            \hline
            1. Fission        & 100 \asset      & 49.50 $\n$, 49.50 $\p$ & 1\%     & 1100 & 549.50 & 549.50 & 0.500 & 1.002 \\
            2. $\beta^+$      & 49.50 $\p$      & 47.98 $\n$         & 3.25\%  & 1100 & 597.48 & 500.00 & 0.543 & 1.005 \\
            3. $\beta^+$      & 50.00 $\p$      & 47.47 $\n$         & 5.54\%  & 1100 & 644.95 & 450.00 & 0.586 & 1.011 \\
            4. $\beta^-$      & 50.00 $\n$      & 48.95 $\p$         & 1\%     & 1100 & 594.95 & 498.95 & 0.541 & 1.012 \\
            5. Fusion         & 54.09 $\n$, 45.36 $\p$ & 99.00 \asset & 1\%    & 1001 & 540.86 & 453.59 & 0.540 & 1.014 \\
            \hline
        \end{tabular}
    \end{center}
\end{table}

In reaction 1, a user fissions 100 base tokens and receives neutrons and protons in the same proportions as $\Sn$ and $\Sp$,
minus the fission fee. In reaction 2, the same user converts all the protons obtained in the fission into neutrons.
The volume of this $\beta^+$ is $49.50 \times 1.002 \approx 49.59$ base tokens. Since this is the only beta decay in the time window,
$\Delta(\tau) \approx 49.59$ and the fee is $\varphi_{\beta^+} \approx 1\% + 0.5 \times 49.59 / 1100 \approx 3.25\%$.
Together, reactions 1 and 2 are the way of buying neutrons from the reactor considered in Theorem~\ref{theorem:UpperBound}.
In reaction 3, another user converts 50 protons into neutrons. Because of the earlier $\beta^+$, the net volume in the time window
is now $\Delta(\tau) \approx 99.84$ and the fee increases to approximately $5.54\%$.
In reaction 4, a third user converts 50 neutrons into protons. This $\beta^-$ partially undoes the previous $\beta^+$ decays and,
since the net volume in the time window remains positive ($\Delta(\tau) \approx 49.84$), it pays only the base fee $\feeBeta^0 = 1\%$.
In reaction 5, a user fuses neutrons and protons, in the same proportions as $\Sn$ and $\Sp$, and receives 99 base tokens.
Note that, throughout these reactions, the neutron price remains $\Pn = 1$, the fusion ratio $q$ moves up with each $\beta^+$ and down with each $\beta^-$,
and the proton price $\Pp$ increases after every reaction, because the fees remain in the reserve (Theorem~\ref{theorem:MonotonicEquityIncrease}).

Now suppose that, after reaction 5, the price of base tokens w.r.t. the peg asset falls first by 20\% and then by a further 30\%
(i.e. $\Pnt$ rises from 1 to 1.25 and then to approximately 1.786), while $R$, $\Sn$ and $\Sp$ do not change.
Table~\ref{tbl:ExampleCrash} shows the effect on the prices of neutrons and protons, measured in the peg asset.

\begin{table}[htbp]
    \begin{center}
        \caption{Effect of falls of the price of base tokens in the worked example. Prices are measured in the peg asset and percentages are changes w.r.t. the previous row.}
        \label{tbl:ExampleCrash}
        \small
        \begin{tabular}{|l|r|r|l|r|r|}
            \hline
            \textbf{Event} & \textbf{Base token price} & $q$ & \textbf{State} & \textbf{Neutron price} & \textbf{Proton price} \\
            \hline
            \hline
            after reaction 5 & 1.000            & 0.540 & pegged   & 1.000            & 1.014            \\
            fall of 20\%     & 0.800 ($-20\%$)  & 0.675 & pegged   & 1.000 ($0\%$)    & 0.573 ($-43.5\%$) \\
            fall of 30\%     & 0.560 ($-30\%$)  & 0.900 & depegged & 0.933 ($-6.7\%$) & 0.124 ($-78.4\%$) \\
            \hline
        \end{tabular}
    \end{center}
\end{table}

After the first fall, the reactor is still in the pegged state: neutrons keep their target price,
while protons lose 43.5\% of their value, more than twice the fall of the base token.
This is consistent with Theorem~\ref{theorem:MarketCrashes}: before the fall, the reserve ratio is $r = 1/0.540 \approx 1.851$,
and the reactor can tolerate a fall of up to $(r - 1/\qStar)/r \approx 40\%$.
Before the second fall, however, the reserve ratio is only $r = 1/0.675 \approx 1.481$, and the reactor can tolerate a fall of up to approximately $25\%$.
The second fall of 30\% exceeds this, and the reactor enters the depegged state: the fusion ratio reaches $\qStar = 0.9$,
neutrons are worth $0.9 \times 1001 / 540.86 \approx 1.666$ base tokens, i.e. $0.933$ units of the peg asset, instead of their target price,
and protons lose most of their remaining value. All four reactions, nevertheless, remain available.

\section{Stability Properties}
\label{sec:Stability}

\name enjoys various stability properties, as proved in this
section. These properties are stated in terms of the auxiliary
concepts defined below and under the assumptions stated in Section~\ref{sec:Assumptions}.

\begin{itemize}
    \item  \textbf{Liabilities}
          \begin{equation*}
              L(R, \Sn) = \Sn \Pn(R, \Sn) = q(R,\Sn) R
          \end{equation*}

    \item \textbf{Reserve Ratio}:
          \begin{equation*}
              r(R,\Sn) = \frac{R}{L(R, \Sn)} = \frac{1}{q(R,\Sn)}
          \end{equation*}

    \item \textbf{Equity}:
          \begin{equation*}
              E(R,\Sn) = R - L(R,\Sn) = (1 - q(R,\Sn))R
          \end{equation*}
\end{itemize}

Note the intuitive nature of these auxiliary concepts. The
liabilities are the portion of the reserve backing neutrons, while
the equity is the portion of the reserve backing protons, and the
reserve ratio indicates by what factor the reserve is larger than
the liabilities.
Since $L = \Sn\Pn$ and $E = \Sp\Pp$, we always have $R = L + E = \Sn\Pn + \Sp\Pp$:
the values of all neutrons and all protons add up exactly to the reserve.
\name neither creates nor destroys value; it splits the value of the reserve between neutrons and protons.
In the pegged state (Section~\ref{sec:PegRegions}), the reserve ratio is $r = R/(\Sn\Pnt) \ge 1/\qStar$.
In the depegged state, it is $r = 1/\qStar$, although $R/(\Sn\Pnt) < 1/\qStar$.

In the proofs, we often omit the arguments of functions for brevity.
For instance, we write $q$ instead of $q(R,\Sn)$.

\subsection{Model and Assumptions}
\label{sec:Assumptions}

The theorems in this section are about the protocol as defined in Section~\ref{sec:Protocol},
executed in an idealized environment. We make the following assumptions about this environment explicit,
together with a note on how a real deployment on a blockchain may depart from them.

\begin{itemize}
    \item[(A1)] \textbf{Atomic and instantaneous reactions.} Every reaction is executed atomically,
          on the reactor state and with the target price observed by the user at the moment the user decides to perform it,
          and no other reaction is executed between consecutive reactions that a theorem considers together
          (e.g. the fission and the $\beta^+$ in the proof of Theorem~\ref{theorem:UpperBound}).
          \emph{In practice}, transactions are included in blocks with some latency, and the order of transactions is chosen by block producers.
          Hence, a reaction may be executed on a state that differs from the state observed by the user,
          and other users may place their transactions before it (front-running).

    \item[(A2)] \textbf{Unrestricted access.} Any user can perform any reaction, of any size, at any time,
          without capacity limits and without costs other than the protocol's fees.
          \emph{In practice}, network congestion and block size limits may delay or restrict reactions,
          and blockchain transaction fees add costs.

    \item[(A3)] \textbf{Finality.} Executed reactions are never reverted.
          \emph{In practice}, blockchain reorganizations (rollbacks) may revert recently executed reactions,
          and users who need certainty must wait for confirmations.

    \item[(A4)] \textbf{Exogenous target price.} The target price $\Pnt$ is given by an external oracle and,
          where stated in a theorem, it remains constant between consecutive reactions.
          The theorems do not assume that $\Pnt$ is accurate, i.e. that it equals the market price of the peg asset in base tokens.
          If it is not accurate, the theorems still hold, but the peg is maintained w.r.t. the oracle's price rather than w.r.t. the market price
          (see Section~\ref{sec:Oracle}).
          \emph{In practice}, oracles are updated at discrete times and with delays, and they may be inaccurate or manipulated.

    \item[(A5)] \textbf{Exact arithmetic.} All quantities are real numbers.
          \emph{In practice}, implementations use numbers of finite precision, and the resulting rounding errors, although tiny, are not zero.

    \item[(A6)] \textbf{Rational price-taking users.} In Theorems~\ref{theorem:UpperBound} and~\ref{theorem:LowerBound},
          a user who wants to buy or sell neutrons compares the price offered by the reactor with the price offered in a secondary market and
          chooses the better one, taking both prices as given.
          \emph{In practice}, some users are not rational, and some may even be hostile (see Remark~\ref{remark:IrrationalUsers}).

    \item[(A7)] \textbf{Protocol fees only.} The only fees are those defined in Section~\ref{sec:Protocol}.
          \emph{In practice}, an implementation may charge additional fees (see Section~\ref{sec:Implementations}).
\end{itemize}

These assumptions simplify the analysis and allow the theorems to be stated precisely and verified formally.
Theorems~\ref{theorem:UpperBound} and~\ref{theorem:LowerBound} rely on all of them.
Theorems~\ref{theorem:MarketCrashes} and~\ref{theorem:NoInsolvency} are statements about reactor states and do not depend on (A1)--(A3), (A6) and (A7).
Theorem~\ref{theorem:MonotonicEquityIncrease} relies on (A1), (A4) and (A5).
Departures from these assumptions in a real deployment do not change the rules of the protocol, but they weaken the guarantees provided by the theorems.
For instance, if accessing the reactor is delayed or costly (departures from (A1), (A2) or (A7)),
secondary market prices can lie outside the peg range of Theorems~\ref{theorem:UpperBound} and~\ref{theorem:LowerBound}
by an amount that depends on these delays and costs.

\subsection{Stability Theorems}
\label{sec:Theorems}

The first stability property satisfied by \name is that, in the
pegged state and under assumptions (A1)--(A7), users have no
incentive to trade neutrons outside the peg range in a secondary
market. This is shown in Theorems~\ref{theorem:UpperBound} and~\ref{theorem:LowerBound}.

\begin{theorem}[Peg Maintenance - Upper Bound]
    \label{theorem:UpperBound}
    Assume that the neutron target price $\Pnt$ remains constant between
    the consecutive actions of fission and $\beta^+$ ($\p \Rightarrow
        \n$), where the number of neutrons obtained is $N$.

    If a user $u$ wants to sell a neutron in the secondary market
    for a price $P$ such that $P > (1 + \fee(\tau)) \Pnt$, where
    $\fee(\tau)$ is the effective fee for the operations of fission
    and then $\beta^+$, then there is no rational user $u^*$ who
    would buy from $u$.

    Furthermore, if $r(R, \Sn) > \frac{1}{q^*}$, $|\Delta(\tau)| \ll R + m$,
    $\Pn N \ll R$, then the effective fee is $\feeEffective \approx
        \frac{r}{(1-\feeFission)(1+(r-1)(1-\feeBeta^0))} - 1$.
\end{theorem}

\begin{proof}
    Assume, for the sake of contradiction, that such a rational $u^*$
    exists. Then $u^*$ would have two options: to buy a neutron from
    $u$ for $P$; or to buy a neutron directly from
    the reactor for $P'$ where $P' = (1 + \feeEffective) \Pn$. Note that
    the second option is available because buying
    neutrons from the reactor is always possible. By definition of $\Pn$, $P' <
        (1 + \feeEffective) \Pnt$. Therefore, buying directly from the
    reactor for $P'$ would have been less costly than buying from $u$ for
    $P$, and would have been the preferred option for a rational user.
    Hence $u^*$ is irrational.

    Now for the effective fee. We define purchasing $N$ neutrons
    as first performing a fission and then a $\beta^+$ using the
    protons from the fission. Thus, we must derive an equation for the
    following question: how many base tokens $m$ do we need in order to
    purchase $N$ neutrons? Let $\Pn^{\downarrow}$ and
    $\Pp^{\downarrow}$ denote the neutron price and proton price after
    the fission, respectively.

    The fission reaction of $m$ base tokens results in (see
    Table~\ref{tbl:user_actions3}):

    \begin{align*}
        \frac{m(1-q)(1-\feeFission)}{\Pp} & \quad \p \text{(protons)}  \\
        \frac{mq(1-\feeFission)}{\Pn}     & \quad \n \text{(neutrons)}
    \end{align*}

    The $\beta^+$ reaction transforms (see
    Table~\ref{tbl:user_actions1}):

    \[
        \frac{\tilde{m}}{\PpAfterFission} \;\p \quad \text{into} \quad
        \frac{\tilde{m}(1-\feeBetaPlus)}{\tilde{\PnAfterFission}} \; \n
    \]

    We can determine $\tilde{m}$ from the amount of protons resulting
    from the fission, assuming all of them will be used in $\beta^+$:

    \begin{align*}
        \frac{\tilde{m}}{\PpAfterFission} & = \frac{m(1-q)(1-\feeFission)}{\Pp}                \\
        \tilde{m}                         & = \frac{m(1-q)(1-\feeFission)\PpAfterFission}{\Pp}
    \end{align*}

    After both reactions, we will have in total $N$ neutrons:

    \begin{align*}
        N & = \frac{mq(1-\feeFission)}{\Pn} + \frac{\tilde{m}(1-\feeBetaPlus)}{\PnAfterFission}                               \\
        N & = \frac{mq(1-\feeFission)}{\Pn} + \frac{m(1-q)(1-\feeFission)\PpAfterFission(1-\feeBetaPlus)}{\Pp\PnAfterFission}
    \end{align*}

    And now we can write $m$ as a function of $N$:

    \[
        m = \frac{\Pp \PnAfterFission \Pn N}{q(1-\feeFission)\Pp \PnAfterFission
            + (1-q)(1-\feeFission)(1-\feeBetaPlus)\PpAfterFission\Pn}
    \]

    Thus, by setting $N = 1$ we obtain the equation for calculating
    how many base tokens are required for purchasing one neutron from the
    reactor.

    We can obtain the effective fee from the following:

    \begin{align*}
        m             & = (1 + \feeEffective)N\Pn                                                                                                   \\
        \feeEffective & = \frac{\Pp \PnAfterFission}{q(1-\feeFission)\Pp\PnAfterFission+(1-q)(1-\feeFission)(1-\feeBetaPlus)\PpAfterFission\Pn} - 1
    \end{align*}

    Since we assume that the neutron target price remains constant
    between operations and that $r > \frac{1}{\qStar}$ so that the peg
    is maintained, we have that $\PnAfterFission = \Pn = \Pnt$. Since
    we also assume that $|\Delta(\tau)| \ll R + m$ then the beta-decay fee
    will be constant so that $\feeBetaPlus \approx \feeBeta^0$. Similarly,
    since we assume that $\Pn N \ll R$ then $r^{\downarrow} = \alpha r
        \approx r$, where $\alpha = \frac{R + m}{R+(1-\feeFission)m}$. By
    applying these assumptions we obtain the following simplified
    effective fee:

    \begin{align*}
        \feeEffective & = \frac{\frac{(1-q)R}{\Sp}}{q(1-\feeFission)(1-q)\frac{R}{\Sp} + (1-q)(1-\feeFission)(1-\feeBeta^0)\frac{(1-\qAfterFission)R\alpha}{\Sp}} - 1 \\
                      & = \frac{1}{(1-\feeFission)(q + \alpha(1-\qAfterFission)(1-\feeBeta^0))} - 1                                                                   \\
                      & = \frac{1}{(1-\feeFission)(q+\alpha(1-\frac{q}{\alpha})(1-\feeBeta^0))} - 1                                                                   \\
                      & = \frac{1}{(1-\feeFission)(q+q(\alpha r - 1)(1-\feeBeta^0))} - 1                                                                              \\
                      & \approx \frac{r}{(1-\feeFission)(1+(r-1)(1-\feeBeta^0))} - 1
    \end{align*}

\end{proof}

\begin{theorem}[Peg Maintenance - Lower Bound]
    \label{theorem:LowerBound}
    Assume that the neutron target price $\Pnt$ remains constant
    between the consecutive actions of $\beta^-$ and fusion.

    If $r(R, \Sn) > \frac{1}{q^*}$, $|\Delta(\tau)| \ll R$, and a user
    $u$ wants to buy a neutron in the secondary market for a price $P$
    such that $P < (1 - \feeEffective) \Pnt$, where $\feeEffective$ is
    the effective fee for selling a neutron after the operations of
    partial $\beta^-$ and fusion, then there is no rational user $u^*$
    who would sell to $u$.

    Furthermore, the effective fee will be $\feeEffective = 1 -
        \frac{(1-\feeFusion)(1-\feeBeta^{0})}{(1-q\feeBeta^{0})}$.
\end{theorem}

\begin{proof}
    Assume, for the sake of contradiction, that such a rational $u^*$
    exists. Then $u^*$ would have had two options: to sell a neutron
    to $u$ for $P$; or to sell a neutron directly to the reactor for $P'$
    where $P' = (1 - \fee(\tau)) \Pn$. By definition of $\Pn$ and the
    fact that $r(R, \Sn) > \frac{1}{q^*}$, $P' = (1 - \fee(\tau))
        \Pnt$. Therefore, selling directly to the reactor for $P'$ would have
    been more profitable than selling to $u$ for $P$, and would have
    been the preferred option for a rational user.  Hence $u^*$ is
    irrational.

    We define selling $N$ neutrons in order to receive $m$ base tokens
    as first performing a partial $\beta^-$, to convert the
    necessary portion $\gamma N$ of our initial neutrons into protons,
    and then performing a fusion with these new protons and the
    remaining $(1-\gamma)N$ neutrons. Thus, we must derive an equation
    for the following question: given $N$ neutrons, how many base tokens
    $m$ do we get? Using Table~\ref{tbl:user_actions3}, we
    have the following:

    \begin{align*}
        \frac{\tilde{m}\qAfterBetaMinus}{\PnAfterBetaMinus}\n + \frac{\tilde{m}(1-\qAfterBetaMinus)}{\PpAfterBetaMinus}\p = \tilde{m}(1-\feeFusion)\text{\asset} & = m\text{\asset}         \\
        \frac{\gamma m_{\betaMinus}}{\Pn}\n = \frac{\gamma m_{\betaMinus}(1-\feeBetaMinus)}{\Pp}\p                                                               & = \betaMinus(\gamma N)\p
    \end{align*}

    $\qAfterBetaMinus$, $\PnAfterBetaMinus$, and $\PpAfterBetaMinus$
    are the fusion ratio, neutron price, and proton price after the
    $\beta^-$ reaction, respectively. To actually obtain the
    equation for $m$ and $\gamma$ we need to expand the terms in the
    equation according to their definitions and use the simplified
    form. Accordingly, we now obtain the following results:

    \begin{align*}
        (1-\gamma)N = \frac{\tilde{m}\SnAfterBetaMinus}{R} \implies \tilde{m} = \frac{(1-\gamma)NR}{\SnAfterBetaMinus} \\
        \implies m = (1-\feeFusion)\tilde{m} = \frac{(1-\feeFusion)(1-\gamma)NR}{\Sn - \gamma N}
    \end{align*}

    We can now obtain the effective fee by doing the following:

    \begin{align*}
        m & = \frac{(1-\feeFusion)(1-\gamma)NR}{(\Sn - \gamma N)}                                   \\
          & = \frac{(1-\feeFusion)(1-\gamma)NR}{(1-\frac{\gamma N}{\Sn})\Sn}\frac{q}{q}             \\
          & = \frac{(1-\feeFusion)(1-\gamma)N\Pn}{q(1-\frac{\gamma N}{\Sn})}                        \\
          & = (1-\feeEffective)N\Pn                                                                 \\
          & \implies \feeEffective = 1 - \frac{(1-\feeFusion)(1-\gamma)}{q(1-\frac{\gamma N}{\Sn})}
    \end{align*}

    We must now derive equations for $\gamma$ from the following:

    \begin{align*}
        \betaMinus(\gamma N) & = \frac{\gamma N (1-\feeBetaMinus)q\Sp}{(1-q)\Sn}                                               \\
        \betaMinus(\gamma N) & = \frac{\tilde{m}\SpAfterBetaMinus}{R} = \frac{(1-\gamma)N\SpAfterBetaMinus}{\SnAfterBetaMinus} \\
        \SpAfterBetaMinus    & = \Sp + \betaMinus(\gamma N)                                                                    \\
        \SnAfterBetaMinus    & = \Sn - \gamma N
    \end{align*}

    Since $|\Delta(\tau)| \ll R$ then $\feeBetaMinus \approx \feeBeta^{0}$

    \begin{align*}
        \betaMinus(\gamma N)                                           & = \gamma N \betaMinus(1)                                               \\
        \gamma N \betaMinus(1)                                         & = \frac{(1-\gamma)N(\Sp + \gamma N \betaMinus(1))}{(\Sn - \gamma N)}   \\
        \gamma \Sn \betaMinus(1) - \gamma^{2}N\betaMinus(1)            & = \Sp + \gamma N \betaMinus(1) - \gamma \Sp - \gamma^{2}N\betaMinus(1) \\
        \gamma \Sn \betaMinus(1) - \gamma N \betaMinus(1) + \gamma \Sp & = \Sp                                                                  \\
        \gamma                                                         & = \frac{\Sp}{\Sn\betaMinus(1) - N \betaMinus(1) + \Sp}                 \\
        \gamma                                                         & = \frac{\Sp}{\betaMinus(\Sn - N) + \Sp}
    \end{align*}

    We can then insert the derived equation for $\gamma$ into the
    equation for $\feeEffective$, where once we expand and simplify
    terms, we obtain the following equation for the effective-fee that
    is independent of the amount of neutrons:

    \begin{equation*}
        \feeEffective = 1 - \frac{(1-\feeFusion)(1-\feeBeta^{0})}{(1-q\feeBeta^{0})}
    \end{equation*}

\end{proof}

\begin{remark}[Irrational and Hostile Users]
    \label{remark:IrrationalUsers}
    Theorems~\ref{theorem:UpperBound} and~\ref{theorem:LowerBound} concern rational users.
    If a user is irrational and decides to trade neutrons in
    a secondary market for a price outside the peg range,
    this has no negative implication for the economic security of \name.
    It just means that the user is willing to
    pay a price to buy neutrons in the secondary market
    that is higher than the price that they could pay by
    buying neutrons directly from the reactor or, conversely,
    willing to accept a price to sell neutrons in
    the secondary market that is lower than the price that they
    would obtain by selling neutrons directly to the reactor.
    The difference is a transfer from the irrational user to their counterparty.

    The same holds for \emph{hostile} users, who are willing to incur losses in order to destabilize the system
    or to impose costs on other users. Such users cannot make the reactor insolvent (Theorem~\ref{theorem:NoInsolvency}),
    cannot prevent other users from performing any reaction, and cannot change the reserve or the prices of neutrons and protons
    other than by performing reactions, whose effects are determined by the rules of the protocol. Using reactions, a hostile user can:
    \begin{itemize}
        \item perform large beta decays in one direction, in order to increase the fee that other users pay for beta decays in the same direction
              during the next time window of length $T$. The hostile user pays this increased fee as well; the fees remain in the reserve
              and benefit proton holders (Theorem~\ref{theorem:MonotonicEquityIncrease}); and beta decays in the opposite direction remain available for the base fee $\feeBeta^0$;
        \item perform large $\beta^+$ decays, in order to shift part of the reserve from backing protons to backing neutrons, which increases the fusion ratio and
              moves the reactor closer to the depegged state (conversely, large $\beta^-$ decays shift part of the reserve from backing neutrons to backing protons).
              This is the behaviour discussed under ``No Reserve Drainage'' in Section~\ref{sec:RelatedWork}.
              Again, the volume-dependent fees make such shifts increasingly costly, and other users can reverse them by performing beta decays in the opposite direction
              for the base fee;
        \item buy or sell neutrons in a secondary market at prices outside the peg range, in order to move the secondary market price temporarily.
              Other users then profit by trading with the hostile user and by trading between the secondary market and the reactor,
              as in the proofs of Theorems~\ref{theorem:UpperBound} and~\ref{theorem:LowerBound}.
    \end{itemize}
    In all these cases, the hostile user bears the cost of the attack. A quantitative analysis of the costs of such attacks is left for future work.
\end{remark}

The second stability property is that stablecoins remain pegged
despite market crashes up to a magnitude that depends on the reserve
ratio.

\begin{theorem}[Peg Robustness during Market Crashes]
    \label{theorem:MarketCrashes}
    Let $\Sn > 0$ and let $r > \frac{1}{q^{*}}$ be the current reserve ratio.
    Consider a crash of the price of base tokens w.r.t. the peg asset that does not change $R$ and $\Sn$,
    and let $x$ and $x'$ be the neutron target price $\Pnt$ (i.e. the price of one unit of the peg asset in base tokens)
    before and after the crash, respectively.
    Then the reactor can tolerate a crash of the price of base tokens of up to $\frac{r-\frac{1}{q^{*}}}{r}$,
    and the new neutron price would still be equal to the new target price $x'$.
\end{theorem}

\begin{proof}
    By the definition of $\Pn$, the peg is maintained after the crash as long as $x' \le
        \frac{q^{*}R}{\Sn}$. Since $r > \frac{1}{\qStar}$ before the crash, we have $q = \frac{\Sn x}{R}$
    and, by the definitions of reserve ratio and
    liabilities, $r = \frac{R}{\Sn x}$. Hence, this inequation can be simplified to $x' \le q^{*} r x$.
    Since $x$ and $x'$ are the prices of 1 unit of the peg asset
    in base tokens, the prices of 1 base token in the peg asset are
    $y=\frac{1}{x}$ and $y'=\frac{1}{x'}$. The inequation can then be
    rewritten as $y' \ge \frac{y}{q^{*}r}$. Therefore, $\frac{y - y'}{y}
        \le \frac{r-\frac{1}{q^{*}}}{r}$.
\end{proof}

Another crucial property is that the reactor never becomes insolvent, which is a
condition defined by having non-negative equity.

\begin{theorem} [No Insolvency]
    \label{theorem:NoInsolvency}
    In all reactor states and for any exchange rate, $E(R, \Sn)\ge 0$.
\end{theorem}

\begin{proof}
    Since $q \le q^* < 1 \Rightarrow E(R, \Sn) = (1 - q)R \ge 0$.
\end{proof}

The following theorem shows that, under the conditions of the
theorem, the equity per proton increases after every operation due
to collected fees. Note that this is one of the main incentives to
hold protons.

\begin{restatable}[Monotonically Increasing Equity per Proton]{theorem}{TheoremMonotonicEquityIncrease}
    \label{theorem:MonotonicEquityIncrease}
    Assuming that the neutron target price, $\Pnt$, remains constant
    between actions, $R, \Sn, \Sp > 0$, and that in the depegged state (i.e. when $q = \qStar$) no
    user transmutes neutrons into protons, for every action $a$,
    $\frac{E(R^a, \Sn^a)}{\Sp^a} \ge \frac{E(R, \Sn)}{\Sp}$, where $R^a$,
    $\Sn^a$, $\Sp^a>0$ are, respectively, the reserve, the number of
    neutrons and the number of protons after action $a$.
\end{restatable}

\begin{proof}
    See Appendix~\ref{sec:appendix_theorem_proofs} for the proof.
\end{proof}

\subsection{Interpretation of the Stability Results}
\label{sec:Interpretation}

Together, the theorems above describe a desirable set of properties
for a stablecoin protocol and show that \name satisfies these properties.
Since these properties are guarantees about a mechanism, under the assumptions of Section~\ref{sec:Assumptions},
it is important to be precise about what they do and do not say.

\begin{itemize}
    \item Theorems~\ref{theorem:UpperBound} and~\ref{theorem:LowerBound} are \emph{frictional no-arbitrage bounds}.
          They show that, in the pegged state, a rational user never buys neutrons in a secondary market for more than $(1 + \feeEffective)\Pnt$
          nor sells neutrons for less than $(1 - \feeEffective)\Pnt$, because the reactor offers a better price.
          The interval between these two prices is, therefore, the range of secondary market prices that do not offer arbitrage opportunities, net of fees.
          These theorems are not equilibrium results: they do not predict at which price within this range neutrons will trade,
          nor how fast secondary market prices will return to this range after a shock. Such questions depend on the behaviour of
          market participants, which is not modelled in this paper.

    \item Theorem~\ref{theorem:MarketCrashes} is a statement about reactor states. It characterizes how large a fall of the price of base tokens
          the pegged state can absorb, as a function of the current reserve ratio. It does not guarantee that the reserve ratio will be high enough
          when a crash happens. That depends on how many users choose to hold protons, which is not modelled in this paper.

    \item Theorem~\ref{theorem:NoInsolvency} holds by construction, since $q \le \qStar < 1$. It expresses \emph{accounting solvency}:
          the protocol never promises neutron holders more of the reserve than the reserve contains, and protons are always entitled to a positive fraction of the reserve.
          It should not be confused with \emph{peg sustainability}. In the depegged state, the reactor is solvent, but neutrons are worth less than their target price.
          What Theorem~\ref{theorem:NoInsolvency} guarantees is that \name never needs liquidations, external capital or a guarantor of last resort,
          and that a holder of neutrons or protons can never lose more than the value of their tokeons.

    \item Theorem~\ref{theorem:MonotonicEquityIncrease} shows that the fees paid by users accrue to proton holders.
          It is one of the main incentives to hold protons, and, hence, to provide the equity on which the stability of neutrons depends.

    \item The formal verification described in Section~\ref{sec:FormalVerification} guarantees that the theorems follow from the definitions and from their hypotheses.
          It does not guarantee that the assumptions of Section~\ref{sec:Assumptions} hold in a real deployment,
          and it does not address strategic behaviour or market equilibrium.
\end{itemize}

In summary, the notion of stability in this paper is a property of the mechanism: it describes what the protocol guarantees,
conditionally on the reactor's state and on the assumptions of Section~\ref{sec:Assumptions}, to any user who interacts with it.
Stability is achieved by allocating the volatility of the reserve to proton holders, not by eliminating it.
How often the required conditions hold in practice, and how strategic users behave, are questions for equilibrium analyses,
simulations and empirical studies, which are outside the scope of this paper and are discussed as future work in Section~\ref{sec:Conclusion}.
Whether this set of properties
is necessary and sufficient for a stablecoin to be considered
stable is a subjective question and may also depend on the intended use
cases of the stablecoin protocol.

\subsection{Oracle Dependence}
\label{sec:Oracle}

\name depends on an external oracle for the target price $\Pnt$ (assumption (A4)). This creates a feedback loop:
the oracle sets the target price; users respond by performing reactions and by trading in secondary markets;
the volume of beta decays determines the beta decay fees; and the fees, in turn, determine the effective prices
at which users can buy and sell neutrons from the reactor (Theorems~\ref{theorem:UpperBound} and~\ref{theorem:LowerBound}).
How well neutrons track the peg asset in secondary markets depends on both the quality of the oracle's signal and this response.

Fission and fusion do not depend on the target price at all (Tables~\ref{tbl:user_actions2} and~\ref{tbl:user_actions3}):
they exchange base tokens for neutrons and protons in the same proportions as $R$, $\Sn$ and $\Sp$.
Therefore, an inaccurate target price cannot be exploited by fission and fusion alone.
Beta decays, on the other hand, convert protons into neutrons and vice-versa at a rate that depends on the fusion ratio and, hence, on the target price.
If the target price is inaccurate, this rate differs from the rate implied by market prices.
For instance, if the oracle reports a price of the peg asset (in base tokens) that is higher than its market price,
the reactor overvalues neutrons relative to protons, and users can profit by converting neutrons into protons ($\beta^-$).
If the oracle reports a lower price, users can profit by converting protons into neutrons ($\beta^+$).
Since protons are leveraged, the relative difference $\delta$ between the reactor's conversion rate and the market's conversion rate
is larger than the relative error of the target price itself: approximately $1/(1-q)$ times larger, for small errors.
The profits of such users are paid by the other tokeon holders, mainly by proton holders, whose equity absorbs the difference.

The volume-dependent beta decay fees limit how much can be extracted in this way.
A beta decay of volume $v$ in the profitable direction yields a gross profit of approximately $\delta v$ and pays a fee of $\varphi v$, where $\varphi \ge \feeBeta^0$.
Hence, mispricings with $\delta \le \feeBeta^0$ cannot be exploited profitably at all.
For larger mispricings, every unit of net volume in the profitable direction increases the fee for further beta decays in that direction
within the time window, and exploitation stops being profitable once the fee reaches $\delta$, i.e. once the net volume in that direction reaches approximately
$(\delta - \feeBeta^0)R/\feeBeta^1$.
With the parameters of the deployment on Ergo ($\feeBeta^0 = 0.5\%$ and $\feeBeta^1 = 0.5$, see Section~\ref{sec:Implementations}),
for instance, a mispricing of $\delta = 5.5\%$ can be exploited only until the net volume of beta decays in the time window reaches approximately 10\% of the reserve.
This is a first-order approximation, which ignores the effect of the beta decays themselves on the fusion ratio.
A precise quantitative analysis is left for future work.

Oracle delays have the same effect as oracle errors, with an error equal to the change in the market price during the delay.
For this reason, the Ergo implementation also rejects oracle data that is older than a certain threshold (Section~\ref{sec:Implementations}).
Random oracle errors in both directions partially offset each other in the net volume $\Delta(\tau)$, which keeps beta decays in both directions available at low fees,
but each error that is exploited still transfers value from tokeon holders to the users who exploit it.
Moreover, a persistent oracle error can be exploited again in each new time window, and the protocol offers no protection against
the manipulation of the oracle itself, whose quality is outside the scope of the protocol.
A model with a stochastic oracle (e.g. where the oracle's price is the market price plus a random error) and with strategic users
would allow these effects to be quantified more precisely, and it is a natural direction for future work (Section~\ref{sec:Conclusion}).

\section{Formal Verification}
\label{sec:FormalVerification}

To obtain stronger formal guarantees and uncover potential issues in
the informal proofs, we formalized the Gluon W protocol using the
Rocq theorem prover. Rocq is an interactive theorem prover based on
the Calculus of Inductive Constructions. We chose Rocq over other
theorem provers such as Isabelle~\cite{Nipkow-Paulson-Wenzel:2002}
or Lean~\cite{10.1007/978-3-030-79876-5_37} due to its ease of use,
our familiarity with it, and the availability of useful libraries.

The scope of the formalization should be stated clearly. It covers the protocol definitions of Section~\ref{sec:Protocol}
and the theorems of Section~\ref{sec:Stability}: it guarantees that each theorem follows from the definitions and from the theorem's hypotheses.
It relies on the axioms that $R$, $\Sn$, $\Sp$ and $\Pnt$ are positive (see below).
It does not cover the implementation of the protocol on a blockchain (Section~\ref{sec:Implementations}),
it cannot guarantee that the assumptions of Section~\ref{sec:Assumptions} hold in a real deployment,
and, like the theorems themselves, it does not address strategic behaviour or market equilibrium (Section~\ref{sec:Interpretation}).

\subsection{Design}

As with any formal verification endeavor, it was critical to choose
the right representation. Since the informal proofs involved
substantial algebraic manipulation, we had to decide how to
represent numbers in a way that aligned closely with the protocol
definition while easing the formalization.  We initially
experimented with the Rocq standard library for
floats~\cite{rocq-stdlib-floats} and rational
numbers~\cite{rocq-stdlib-qarith}, but ultimately decided against
this approach, as we would have to manually prove many basic
algebraic facts and inequalities to make the libraries useful.
Although using the float library might make sense when formalizing a
protocol implementation in a language like Solidity, it proved
inefficient for theorem proving. In the end, we chose to use the
Rocq standard library for real numbers~\cite{rocq-stdlib-reals}. It
offers the most expressive numerical representation, encompassing
both rational and irrational numbers, and includes a rich set of
lemmas that simplify algebraic manipulations and facilitate
formalization.

Defined below are some of the relevant datatypes we used for the
formalization. In the formalization, we make use of the word
\emph{Coin} instead of \emph{Token}, or \emph{Tokeon}.

\begin{coq}
Definition StableCoins : Type := R.
Definition VolatileCoins : Type := R.
Definition BaseCoins : Type := R.
Definition ExchangeRate : Type := R.
Definition TimePeriod : Type := nat.
Definition Timestamp : Type := nat.
Definition QStar : Type := {x : R | 0 < x < 1}.
Definition FissionFee : Type := {x : R | 0 < x < 1}.
Definition FusionFee : Type := {x : R | 0 < x < 1}.
Definition BetaDecayFee0 : Type := {x : R | 0 < x}.
Definition BetaDecayFee1 : Type := {x : R | 0 < x}.

Record ReactorState :=
{
    baseCoins : BaseCoins;
    stableCoins : StableCoins;
    volatileCoins : VolatileCoins;
}.

Record StableCoinState :=
{
    reactorState : ReactorState;
    exchangeRate : ExchangeRate;
}.

Inductive Reaction : Type :=
| FissionReaction (baseCoins : BaseCoins)
| FusionReaction (baseCoins : BaseCoins)
| BetaDecayPosReaction (volatileCoins : VolatileCoins)
| BetaDecayNegReaction (stableCoins : StableCoins).

Definition Trace : Type :=
list (StableCoinState * Timestamp * Reaction).

Record State :=
{
    stableCoinState : StableCoinState;
    reactions : Trace;
}.

Inductive Action : Type :=
| BuyStableCoin
| SellStableCoin.
\end{coq}

The protocol parameters $q^*$, $\feeFission$, $\feeFusion$,
$\feeBeta^0$, $\feeBeta^1$, and  $T$ are expressed as \coqe{QStar},
\coqe{FissionFee}, \coqe{FusionFee}, \coqe{BetaDecayFee0},
\coqe{BetaDecayFee1}, and \coqe{TimePeriod} respectively. Since most
protocol parameters are bounded real numbers, we define them using
Rocq's \emph{Sigma Type}, which embeds the bounds as part of the
type. This allows us to conveniently use the bounds in proofs via
the \coqe{destruct} tactic. The record \coqe{ReactorState} keeps
track of the number of \coqe{baseCoins}, \coqe{stableCoins}, and
\coqe{volatileCoins} at any point in time and these fields mirror
the variables $R$, $\Sn$ and $\Sp$ defined above.

The record \coqe{StableCoinState} keeps track of the
\coqe{reactorState}, and the \coqe{exchangeRate}. The field
\coqe{exchangeRate} corresponds to $\Pnt$ defined above. The record
\coqe{State} is composed of the \coqe{stableCoinState} and the
\coqe{trace}. The \coqe{trace} is a history of all the reactions
that occurred ordered from the most recent to least recent. Every
entry in the list is a tuple of the \coqe{StableCoinState} before
the reaction, the \coqe{Timestamp} when the reaction took place and
the \coqe{Reaction} itself.  The \coqe{trace} is useful for
calculating $\Delta(\tau)$ in order to obtain the $\feeBetaPlus$ and
$\feeBetaMinus$. We could have defined one record called the
\coqe{State} that keeps track of everything but we adopted a
composite structure to keep things organized and more importantly so
the type \coqe{Trace} can refer to the \coqe{StableCoinState}.

The \name protocol assumes that $R$, $\Sn$, $\Sp$, and $\Pnt$ are
always positive. These assumptions are formalized as \coqe{Axiom}s
and used throughout the proofs.  While we initially encoded these
facts in the types \coqe{BaseCoins}, \coqe{VolatileCoins},
\coqe{StableCoins}, and \coqe{ExchangeRate} using \emph{Sigma
    Types}, this approach complicated function definitions by requiring
explicit proofs for each return value. The \name protocol
definitions are formalized as functions analogous to their
definitions above.  In the formalization, we also define functions
like \coqe{execute} that take in a \coqe{state : State},
\coqe{reaction : Reaction}, and \coqe{timestamp : Timestamp} as
input and returns a new \coqe{State} as output as a result of
executing the reaction. This function proves to be useful in the
formalization of several theorems. We also define a function called
\coqe{is_valid_state} that takes in a \coqe{state : State} as input
and returns a \coqe{Prop} expressing the correctness of the record
\coqe{State}.

\subsection{Formalization of Theorems}

The process of formalizing the theorems proved to be extremely
fruitful. Apart from the obvious benefit of obtaining stronger
guarantees, it helped us recognize issues in the informal proofs and
the protocol itself and make adjustments accordingly. While working
on the formal proofs, we made sure to replicate the informal proofs
as closely as possible while striving for simplicity and clarity.

\subsubsection{Theorem \ref{theorem:UpperBound}}

The formal statement of the theorem is as follows:

\begin{coq}
Theorem peg_maintenance_upper_bound :
forall
    (timestamp : nat)
    (m : R)
    (s1 s2 : State)
    (offer : Offer)
    (betaDecayPosFeeVal : R)
    (gamma : R)
    (k rr fissFee b0 effFee primaryMarketOffer
    secondaryMarketOffer e0 e1 : R),

k > 0 ->
m > 0 ->
s2 = execute (s1) (FissionEvent (m) (timestamp) ->
e0 = target_price (s1.(stableCoinState)) ->
e1 = target_price (s2.(stableCoinState)) ->
betaDecayPosFeeVal = k * extract_value (betaDecayFee0) ->
rr = reserve_ratio (s1.(stableCoinState)) ->
fissFee = extract_value (fissionFee) ->
b0 = extract_value (betaDecayFee0) ->
(
    effFee = get_effective_fee (timestamp) (s1) (s2) 
            (gamma) (betaDecayPosFeeVal) (BuyStableCoin)
) ->
offer.(action) = SellStableCoin ->
(
    primaryMarketOffer = get_primary_market_offer (timestamp) (s1) (s2) 
                        (gamma) (betaDecayPosFeeVal) (BuyStableCoin)
) ->
secondaryMarketOffer = offer.(value) ->
(/extract_value (qStar)) < rr ->
((1 + effFee) * target_price (s1.(stableCoinState))) < (offer.(value)) ->
effFee >= 0 ->
stablecoin_price (s1.(stableCoinState)) <> 0 ->
betaDecayPosFeeVal < 1 ->
e0 = e1 ->
(
    get_rational_choice 
    (BuyStableCoin) (primaryMarketOffer) (secondaryMarketOffer) = Primary
) /\
(
    effFee <
    ((rr) / ((1 - fissFee) * (1 + ((rr - 1) * (1 - (k * b0)))))) - 1
).
\end{coq}

The formal proof for this theorem involved two major goals.  To
prove the first goal that no rational user $u^*$ would buy a stable
tokeon from the secondary market for a price higher than what he/she
is getting in the primary market, we made use of a proof by
contradiction mirroring the informal proof. We defined a function
called \coqe{get_rational_choice} that returns the rational choice
based on whether $u^*$ is either buying or selling a neutron.
The function definition is given below:
\begin{coq}
Definition get_rational_choice
    (action : Action)
    (primaryMarketOffer : R)
    (secondaryMarketOffer : R) : Choice :=
match action with
| BuyStableCoin =>
    if Rlt_dec secondaryMarketOffer primaryMarketOffer
    then Secondary
    else Primary
| SellStableCoin =>
    if Rgt_dec secondaryMarketOffer primaryMarketOffer
    then Secondary
    else Primary
end.
\end{coq}
Based on the function definition above, if $u^*$ is looking to buy a neutron
the rational choice is to choose the cheaper alternative. For example, $u^*$ will only
choose to buy from the secondary market if the price is cheaper than the primary market.
Similarly, if $u^*$ is looking to sell a neutron, the rational choice is to choose
the more expensive alternative. For example, $u^*$ will only choose to sell to the secondary
market if the price is more expensive than the primary market.

The second part of the informal proof derives an expression for $m$
which gives us the number of base tokens required to obtain $N$
neutrons. The proof then uses this expression to obtain an
expression for $\feeEffective$ and performs algebraic
simplifications based on the assumptions.

The formal proof reflects a similar structure and we defined
functions

\coqe{base_coins_for_n_stable_coins}, and \coqe{get_effective_fee} that reflect $m$, and $\feeEffective$
respectively. We use the function \coqe{get_effective_fee} to obtain
the $\feeEffective$ for buying a neutron and perform algebraic
manipulations to derive an upper-bound. Rather than deriving the
value $m$ from the protocol reactions, we make use of an elegant
shortcut and prove the correctness of the function
\coqe{base_coins_for_n_stable_coins}. We did so by defining another
function called \coqe{stablecoins_from_m_basecoins} that returns the
neutrons obtained from performing \emph{Fission} on the base
tokens and then \emph{Beta Decay +} on the protons through
the reactor equations.  We proved that calling
\coqe{stablecoins_from_m_basecoins} on the output of
\coqe{base_coins_for_n_stable_coins} gives us the same neutrons
we required initially.

Formalizing this theorem revealed several subtle issues. First, we
identified missing terms in the denominator when computing the value
of $m$. In the original proof of Theorem~\ref{theorem:UpperBound},
we incorrectly assumed that the price of the proton remains
unchanged before and after the fission reaction---an assumption
invalidated by Theorem~\ref{theorem:MonotonicEquityIncrease}, which
shows that each reaction increases the equity per proton,
i.e., its price. When deriving the value $m$ in the informal proof
we incorrectly assumed that the final expression is completely
independent of $m$. This assumption is wrong as $\feeBetaPlus$
depends on $\Delta(\tau)$ that takes into account the volume of the
beta decay reaction that is yet to happen. This makes the
$\feeBetaPlus$ depend on $m$ as $m$ ultimately determines how many
protons we get that would influence the value
$\Delta(\tau)$. Obtaining an expression for $m$ that is independent
of $m$ proved to be hard so we had to make assumptions about the
value of $\feeBetaPlus$.  In the informal proof we
assume that $|\Delta(\tau)| << R + m$ which makes $\feeBetaPlus \approx
    \feeBeta^0$. In the formalization we assume that $\feeBetaPlus = k *
    \feeBeta^0$ where $k \in R$ and $k > 0$.  The informal proof of
Theorem~\ref{theorem:UpperBound} differs slightly from the
formalized proof when it comes to the effective fee. In the informal
proof, an approximation is derived for the effective whereas in the
formalization an upper bound is derived as it is tricky to formalize
the notion of approximately equal.  By removing the term $\alpha$
since $\alpha \approx 1$, the informal proof does derive an upper
bound but the actual value is very close to the upper bound hence
the $\approx$ symbol is used.

\subsubsection{Theorem \ref{theorem:LowerBound}}

The formal statement of the theorem is as follows:

\begin{coq}
Theorem peg_maintenance_lower_bound :
forall
    (timestamp : nat)
    (s1 s2 : State)
    (offer : Offer)
    (primaryMarketOffer secondaryMarketOffer sC e0 e1 b0 rr k
    betaDecayNegFeeVal effFee gamma q fusFee s_0 p_s_0 : R),

s2 = execute (s1) (BetaDecayNegEvent (sC)) (timestamp) ->
q = fusion_ratio (s1.(stableCoinState)) ->
fusFee = extract_value (fusionFee) ->
s_0 = get_stablecoins (s1.(stableCoinState).(reactorState)) ->
s_0 > 1 ->
p_s_0 = stablecoin_price (s1.(stableCoinState)) ->
e0 = target_price (s1.(stableCoinState)) ->
e1 = target_price (s2.(stableCoinState)) ->
e0 = e1 ->
b0 = extract_value (betaDecayFee0) ->
rr = reserve_ratio (s1.(stableCoinState)) ->
rr > /extract_value (qStar) ->
k > 0 ->
betaDecayNegFeeVal = k * b0 ->
betaDecayNegFeeVal < 1 ->
(
    effFee = get_effective_fee (timestamp) (s1) (s2) 
            (gamma) (betaDecayNegFeeVal) (SellStableCoin)
) ->
offer.(action) = BuyStableCoin ->
(
    primaryMarketOffer = get_primary_market_offer (timestamp) (s1) (s2)
                        (gamma) (betaDecayNegFeeVal)(SellStableCoin)
) ->
secondaryMarketOffer = offer.(value) ->
(
    ((1 - effFee) * target_price (s1.(stableCoinState))) >
    (secondaryMarketOffer)
) ->
(
    gamma =
    ((1 - q) * s_0) / (((s_0 - 1) * (1 - betaDecayNegFeeVal) * q) +
    ((1 - q) * s_0))
) ->
(
    get_rational_choice 
    (SellStableCoin) (primaryMarketOffer) (secondaryMarketOffer) = Primary
)
/\
(
    effFee =
    1 - (((1 - fusFee) * (1 - betaDecayNegFeeVal)) /
    (1 - (q * betaDecayNegFeeVal)))
).
\end{coq}

The formalization of Theorem~\ref{theorem:LowerBound} is similar to
the formalization of Theorem~\ref{theorem:UpperBound} and the
lessons learned from the formalization of Theorem~\ref{theorem:UpperBound} streamlined the process. The first part of
the theorem statement that says no rational user $u^*$ would sell a
neutron in the secondary market for a price lower than what
he/she is getting in the primary market is proved using a proof by
contradiction. For deriving the value of the effective fee, we make
use of the function \coqe{get_effective_fee} to obtain an expression
for the effective fee and then perform algebraic manipulations based
on the theorem assumptions to derive the final value. In this
formal proof, we derive an exact value for the effective fee as
opposed to an upper bound derived in the formal proof of
Theorem~\ref{theorem:UpperBound}.

\subsubsection{Theorems \ref{theorem:MarketCrashes} and \ref{theorem:NoInsolvency}}

The formal statement of the theorems is as follows:

\begin{coq}
Theorem peg_robustness_during_market_crashes :
forall
    (s1 s2 : State),

get_stablecoins (s1.(stableCoinState).(reactorState)) > 0 /\
reserve_ratio (s1.(stableCoinState)) > (1 / extract_value (qStar)) /\
target_price (s1.(stableCoinState)) > 0 /\
target_price (s2.(stableCoinState)) > 0 /\
(
    get_stablecoins (s1.(stableCoinState).(reactorState)) /
    get_basecoins (s1.(stableCoinState).(reactorState))) =
    get_stablecoins (s2.(stableCoinState).(reactorState)) /
    get_basecoins (s2.(stableCoinState).(reactorState))
) /\
base_coin_price_crash (s1) (s2) <=
(
    reserve_ratio (s1.(stableCoinState)) - (1 / extract_value (qStar)) /
    reserve_ratio (s1.(stableCoinState))
) ->
(
    stablecoin_price (s2.(stableCoinState)) =
    target_price (s2.(stableCoinState))
).
\end{coq}

\begin{coq}
Theorem insolvency :
forall
    (s : State),
equity (s.(stableCoinState)) >= 0.
\end{coq}

The formal proofs of both these theorems were
relatively straightforward and followed the same argument as the informal proofs.

\subsubsection{Theorem \ref{theorem:MonotonicEquityIncrease}}

The formal statement of the theorem is as follows:

\begin{coq}
Theorem monotonic_equity_increase :
forall
    (s1 s2 : State)
    (e : Event)
    (t : Timestamp),
is_valid_state (s1) /\
is_valid_state (s2) /\
s2 = execute (s1) (e) (t) /\
(
    target_price (s1.(stableCoinState)) =
    target_price (s2.(stableCoinState))
) /\
(is_depeg (s1.(stableCoinState)) -> forall x, e <> BetaDecayNegEvent x) ->
(
    reservecoin_price (s2.(stableCoinState)) >=
    reservecoin_price (s1.(stableCoinState))
).
\end{coq}

Formalizing this theorem took significant amount of time primarily
because of the sheer number of cases to consider. In the first
version of the informal proof, we were not considering the
possibility that the value of the fusion ratio $q$ might move from a
pegged to a de-pegged state or vice-versa after performing the
reaction. Working on the formal proof, uncovered this wrong
assumption and we had to revise the proof to account for all
possibilities which greatly increased the number of cases to
consider. Since we had to account for all $4$ reactions and each
reaction having $4$ sub-cases we had about $16$ cases to consider.
While working on one of these cases (the user performs a
$\betaMinus$ reaction while the fusion ratio $q$ is in a de-pegged
state) we realized the theorem statement does not hold. To account
for this, we had to modify the theorem statement.

\subsection{General Remarks}

Rocq's \coqe{Search} tactic proved to be quite useful when searching
for relevant theorems and lemmas to apply.  Most of the formal
proofs are written in backward reasoning style where we apply
theorems/lemmas whose conclusion is the goal we are trying to
prove and then proceed to prove that the assumptions of the
applied theorem/lemma also hold. We made extensive use of tactics
like \coqe{lra}, \coqe{nra}, and \coqe{lia} to resolve easy goals.
We also defined a \coqe{Module} called \coqe{HelperLemmas} where
we proved various algebraic inequalities/equalities related to
real numbers. These helper lemmas proved to be quite useful
throughout the formalization.

\section{Related Work}
\label{sec:RelatedWork}

This section compares \name with Djed, its closest predecessor among stablecoin protocols, with structured finance, and with other forms of private money.

\subsection{Djed}
\label{sec:Djed}

The conception of \name took into account lessons learned from Djed
\cite{DjedICBC2023,DjedEprint}. The main improvements in comparison
to Djed are:

\begin{itemize}

    \item
          In Djed users are forbidden to redeem reservecoins when the reserve
          ratio is below a threshold. Although this is beneficial to
          stablecoin holders, it is very undesirable for potential reservecoin
          buyers, since they may remain unable to redeem their reservecoins
          for an unbounded amount of time. In \name, users are never forbidden
          to perform any of the four reactions. In particular, users can
          always redeem their protons by first transmuting part of them to
          neutrons and then fusing their protons and neutrons back to
          base tokens.

    \item
          In Djed, the minting and burning fees are fixed. Therefore, Djed can
          only tolerate oracle delays or manipulations up to a certain limit.
          To have a sufficiently high tolerance, the fees need to be high. But
          high fees are unattractive to users. In \name, on the other hand,
          the beta decay fees depend on the volume of recent transactions and
          on the volume of the current transaction. This allows the fee to be
          small for small transactions in times of low volume, but increase in
          times of high volume to protect against large transactions that
          would attempt to exploit oracle delays or manipulations.

\end{itemize}

\noindent
However, to achieve these improvements, some stability properties
that were provable for Djed are not provable for \name. They are:

\begin{itemize}

    \item
          No Bank Runs for Stablecoins: this property is not provable for
          \name because, due to the volume-dependent beta decay fees, neutron holders who redeem
          their neutrons earlier within a time window may enjoy a lower fee than those who redeem later.
          Therefore, there is an incentive to be early.
          This first-mover advantage is, however, limited in several ways.
          First, it comes only from the beta decay fees: the fission and fusion fees are constant.
          Second, it is bounded: redeeming neutrons requires a $\beta^-$ followed by a fusion (as in the proof of Theorem~\ref{theorem:LowerBound}),
          and the difference between the $\beta^-$ fees paid by a later and by an earlier redeemer is driven by the net volume of $\beta^-$ decays
          performed in the meantime within the time window, relative to the reserve and multiplied by $\feeBeta^1$.
          Moreover, the $\beta^-$ fee applies only to the fraction of the redeemed neutrons that is converted into protons.
          Third, it is temporary: as earlier redemptions leave the time window, the fee returns to $\feeBeta^0$.
          Fourth, redemptions by other users never decrease the price of the remaining neutrons.
          In the pegged state, both $\beta^-$ and fusion decrease $\Sn\Pnt/R$ (Section~\ref{sec:PegRegions}); hence, they cannot move the reactor into the
          depegged state, and the neutron price remains equal to the target price.
          In the depegged state, a $\beta^-$ decreases $\Sn$ without changing $R$ and, therefore, increases the neutron price $\qStar R/\Sn$;
          and a fusion multiplies $R/\Sn$ by $\left(1 - (1-\feeFusion)\frac{m}{R}\right)/\left(1 - \frac{m}{R}\right) \ge 1$ (where $m$ is as in the fusion row of Table~\ref{tbl:user_actions2}),
          and, therefore, does not decrease the neutron price either.
          Hence, unlike depositors in a run on a bank with fractional reserves, who may lose their entire deposits if they are late,
          neutron holders who redeem later than others lose at most a bounded and temporary fee difference.
          Like Djed, apart from the fees, \name ensures that all neutron holders are treated equally.

    \item
          No Reserve Drainage: although in \name it is still impossible to
          outrightly drain the reserve, it is possible, under certain
          conditions, to shift part of the portion of reserves backing
          neutrons (or protons) to the portion backing protons (or neutrons,
          respectively). This means that \name may behave counterintuitively
          with respect to how much of reserves are backing neutrons and how
          much of reserves are backing protons when the reserve ratio is low.

    \item
          Bounded Dilution: this property required Djed to forbid minting of
          reservecoins when the reserve ratio was above a threshold. In \name,
          a deliberate choice was made, for the sake of improved user
          experience, not to prohibit any action.

\end{itemize}

\subsection{Structured Finance and Collateralized Debt Obligations}
\label{sec:CDO}

Since \name splits an asset into a stable sub-asset and a more volatile sub-asset, it is natural to ask how it relates to structured finance
and, in particular, to collateralized debt obligations (CDOs).
In structured finance, a pool of assets such as loans, bonds or mortgages is assembled, and a prioritized capital structure of claims,
known as tranches, is issued against the pool: junior tranches absorb losses first, and senior tranches absorb losses only after
the junior tranches have been exhausted~\cite{CovalJurekStafford2009}.
Klages-Mundt et al.~\cite{KlagesMundt2020} and Klages-Mundt and Minca~\cite{KlagesMundtMinca} have observed that
non-custodial stablecoins structurally resemble dynamic versions of such risk transfer instruments,
with stablecoin holders holding an instrument similar to senior debt and speculators bearing the losses and gains.

\name indeed shares the basic idea of prioritization. As explained in Section~\ref{sec:introduction}, neutrons are similar to a senior claim on the reserve,
and protons are similar to a junior, residual claim. The identity $R = \Sn\Pn + \Sp\Pp$ (Section~\ref{sec:Stability})
mirrors the fact that the tranches of a CDO, together, are claims on the whole pool.
In the terminology of structured finance, the portion $(1-q)R$ of the reserve that backs protons plays the role of the cushion that protects the senior claim.
Nevertheless, \name differs from CDOs in fundamental ways, which concern precisely the features that have been identified as causes of the failures of CDOs
in the financial crisis of 2007--2008~\cite{CovalJurekStafford2009}:

\begin{itemize}
    \item \emph{What is pooled.} A CDO pools credit-sensitive assets, whose payoffs depend on whether borrowers default.
          The risk of its senior tranches, therefore, depends crucially on the probabilities of default and on how correlated the defaults are.
          Coval et al.\ show that modest errors in estimating these parameters can cause a tranche rated AAA to default with reasonable likelihood,
          and that such errors are further amplified when CDOs are built from tranches of other CDOs (``CDO$^2$'')~\cite{CovalJurekStafford2009}.
          The reserve of \name, in contrast, consists of a single asset: the base token. \name makes no loans; there are no borrowers and no defaults
          and, hence, no default probabilities or default correlations to be estimated.
          The only risk borne by the reserve is the price risk of the base token,
          and the value of the reserve, measured in the peg asset, can be computed at any time from $R$ and the target price.

    \item \emph{Transparency and information.} Investors in structured finance products relied on credit ratings,
          which turned out to be fragile~\cite{CovalJurekStafford2009}. Moreover, an economic rationale for pooling and tranching is an informational advantage
          of the issuer or intermediary over investors; in perfect capital markets, such repackaging would be irrelevant~\cite{DeMarzo2005}.
          In \name, there is neither an issuer nor an intermediary with private information. The reserve, the supplies $\Sn$ and $\Sp$,
          and the rules that determine the prices of neutrons and protons are public on the blockchain, and anyone can verify the state of the reactor at any time.

    \item \emph{Continuous creation and redemption.} The tranches of a CDO are typically issued once, against a given pool,
          and are traded afterwards in secondary markets. In \name, neutrons and protons can be created (fission) and redeemed (fusion) at any time by any user,
          at prices determined by the protocol's rules, and they can be converted into each other (beta decays).
          This ties their secondary market prices to the value of the reserve (Theorems~\ref{theorem:UpperBound} and~\ref{theorem:LowerBound}).

    \item \emph{Losses of the senior claim.} When the losses of a CDO's pool exceed the size of its junior tranches, its senior tranches default.
          In \name, when the price of base tokens falls so much that the reserve can no longer give neutrons their target price,
          the reactor enters the depegged state (Section~\ref{sec:PegRegions}): the neutrons' claim is capped at the fraction $\qStar$ of the reserve,
          which all neutron holders share equally, while protons keep the fraction $1 - \qStar$.
          There is no default, no liquidation and no legal process, and all reactions remain available.

    \item \emph{Leverage.} The leverage of protons is endogenous: it is determined by the fusion ratio, which changes with the price of base tokens
          and with the reactions performed by users (Section~\ref{sec:Protocol}). In a CDO, by contrast, the size of each tranche relative to the pool
          is fixed when the CDO is issued.
\end{itemize}

\name does share with structured finance an important limitation: a senior claim is safe only as long as the junior claim is large enough to absorb losses.
In \name, neutrons keep their target price only as long as the reserve ratio stays above $1/\qStar$, and a sufficiently large crash of the price of base tokens
depegs them (Theorem~\ref{theorem:MarketCrashes}). Coval et al.\ describe senior tranches as resembling economic catastrophe bonds, since they are designed
to default only in the event of extreme economic duress~\cite{CovalJurekStafford2009}. Similarly, neutrons lose their peg precisely in the event of an extreme fall
of the price of the base token. Furthermore, nothing prevents anyone from deploying another reactor whose base tokens are the protons of an existing reactor.
Such a construction would be analogous to a CDO$^2$ and would compound leverage. It is outside the protocol described in this paper.

Finally, \name differs from those non-custodial stablecoins in which the positions of speculators are liquidated when the value of their collateral falls too much.
Klages-Mundt and Minca show that such stablecoins face deleveraging feedback effects that cause illiquidity during crises and exacerbate drawdowns~\cite{KlagesMundtMinca}.
\name has no liquidations: the protocol never sells base tokens from the reserve. In a crash, the loss in value of the reserve is absorbed first by protons and,
once the reactor is in the depegged state, shared by neutrons and protons in fixed proportions.

\subsection{Private Money}
\label{sec:PrivateMoney}

Stablecoins backed by reserves are closely related
to various forms of private money, such as eurodollars and the banknotes that circulated in the nineteenth century, for instance during the free banking era in the United States.
Gorton and Zhang argue that stablecoins are similar to such banknotes, and that circulating private money is not an effective medium of exchange
because it is not always accepted at par and because its issuers are vulnerable to destabilizing runs~\cite{GortonZhang2023}.
Economic theory and history show that, to be stable, these forms of
private money require sufficient reserves, convertibility/redeemability,
transparency, issuance by reputed and regulated entities,
and guarantors of last resort in the event that erosion of trust causes
instability. \name satisfies all
the requirements that are applicable. Gluon maintains a reserve ratio
of at least $1 / \qStar$ (which is greater than 100\%).
Gluon's stablecoins can always be redeemed for the underlying reserve asset,
by performing a beta decay and a fusion. Gluon's reserves are fully transparent
in real-time on the blockchain. Gluon is a fully autonomous protocol
where stablecoins are issued directly by users interacting with a smart contract.
Therefore, there is no entity issuing and operating the stablecoin.
Nevertheless, note that the purpose of regulating issuing entities
is to ensure that they follow rules. Although Gluon, being fully autonomous,
does not have any entity operating it, Gluon is guaranteed to operate autonomously
in accordance with the rules implemented in the smart contract. Therefore,
to the extent that the smart contracts correctly implement the \name protocol
and that the \name protocol satisfies the rules of some relevant regulations,
the regulatory requirement can be considered satisfied,
even though it is not literally applicable. Finally, a guarantor of
last resort is not necessary because \name never becomes insolvent (see Theorem \ref{theorem:NoInsolvency}).

\section{Implementations}
\label{sec:Implementations}

The \name protocol has been implemented in Ergoscript and deployed on the Ergo blockchain.
The protocol can be used at \url{https://gluon.gold}. This is the first ever decentralized gold-pegged stablecoin:
the price of neutrons in this deployment is pegged to the price of 1g of gold.

The currently live deployment (named \texttt{gluon-gold-v2} and corresponding to the revision tagged \texttt{v2} in the repository of the smart contracts)
uses the following parameter values: $\qStar = 0.66$, $\feeFission = 0.1\%$, $\feeFusion = 0.5\%$, $\feeBeta^0 = 0.5\%$ and $\feeBeta^1 = 0.5$.
The time window of length $T$ is implemented with 14 buckets of 720 blocks each (approximately one day per bucket),
i.e. it is approximately 14 days long, and the volume of the beta decay being performed is included in $\Delta(\tau)$.
The deployment rejects oracle data that is older than 34 blocks (approximately 70 minutes).
Besides the protocol's fees, which remain in the reserve, the deployment charges additional fees, which are paid to other addresses
(cf.\ assumption (A7) in Section~\ref{sec:Assumptions}):
a development fee of initially 0.5\% of the value transacted, which decreases linearly to zero as the total amount of development fees paid approaches a fixed limit;
an oracle fee of 0.1\% of the value transacted in beta decays;
and an optional fee of 0.4\% for the user interface through which a reaction is submitted.

{\raggedright
The source code of the smart contracts can be inspected in
\url{https://github.com/StabilityNexus/Gluon-Ergo-Contracts}. The
source code of the web UI is available at
\url{https://github.com/StabilityNexus/Gluon-Ergo-UI}. A typescript
SDK to interact with the smart contracts can be used as described in
\url{https://github.com/StabilityNexus/Gluon-Ergo-SDK}. Two simulators
of the protocol, both written in Python but with distinct goals, are available in
\url{https://github.com/StabilityNexus/Gluon-Simulation} and
\url{https://github.com/StabilityNexus/Gluon-PyGluon-Simulator}. And the
formalization of the stability theorems and their proofs can be
found in
\url{https://github.com/StabilityNexus/Gluon-Formalization-Coq}.
\par}

\section{Conclusions and Future Work}
\label{sec:Conclusion}

The \name protocol is the first of a family of protocols whose main
characteristic is the ability to split (\emph{fission}) a volatile
asset into a stable sub-asset and an even more volatile sub-asset and
merge (\emph{fusion}) them back. It is only the second stablecoin
protocol, after Djed, to have stability theorems proven and formally
verified. Besides its theoretical foundations, \name is currently
being battle-tested in practice, as the basis for the first
decentralized gold-pegged stablecoin.

This paper deliberately focuses on the definition of the protocol and on theorems and proofs about it.
The resulting guarantees are properties of the mechanism. They hold conditionally on the reactor's state and on the assumptions stated in Section~\ref{sec:Assumptions},
and they are achieved by allocating the volatility of the reserve to proton holders, not by eliminating it (Section~\ref{sec:Interpretation}).

In our current and future work,
we are exploring variations of this protocol, particularly by looking
at different options for the definition of the fusion ratio and alternative approaches for
beta decays.
The key requirement for beta decays is
protection against oracle issues (Section~\ref{sec:Oracle}). Besides
the linear function of volume approach described here, other approaches could be pursued.
For instance, the two-price oracle approach of Djed Shu \cite{DjedShu}
or the exponentially decaying volume approach of Orb \cite{OrbOracle}
contain promising ideas that could be adapted to the context of beta decays
and could be fruitful directions for future work.

Simulations and experimental analyses are a natural complement to the theorems in this paper, and they are left for future work.
Examples include: simulating the reactor under historical and synthetic price paths of base tokens, including severe crashes,
in order to estimate how often and for how long the depegged state is reached for different values of $\qStar$ and of the initial reserve ratio;
simulating oracle delays, noise and manipulation, in order to quantify the limits on oracle exploitation discussed in Section~\ref{sec:Oracle} more precisely
and to compare the linear volume-based beta decay fees with alternative approaches;
simulating waves of redemptions and attacks by hostile users (Remark~\ref{remark:IrrationalUsers});
and analyzing on-chain data of the deployment on Ergo.

Another direction for future work is to embed the protocol in models with strategic agents, in order to complement the mechanism-level guarantees proven here
with equilibrium analyses. Examples include:
(i) strategic trading, where agents choose between interacting with the reactor and trading in secondary markets,
with payoffs that depend on fees and on expected future states;
(ii) a stochastic oracle, whose price equals the market price plus a random error, in order to study stability under imperfect signals;
and (iii) the timing of redemptions as a coordination game, in order to characterize equilibrium behaviour and welfare.

There are opportunities for future work on the formalization as well. For the
formal proof of Theorem~\ref{theorem:LowerBound}, we assume that the
expression for $\gamma$ is equal to the one derived in the informal proof of Theorem~\ref{theorem:LowerBound} rather than deriving this value from the
equations of the reactions. The next step would be to define a
function called \coqe{gamma} that returns the expression $\gamma$ and
prove its correctness similarly to how we proved the correctness of the
function \coqe{base_coins_for_n_stable_coins} in the formalization of
Theorem~\ref{theorem:UpperBound}. It may also be possible to reduce some redundancies in the proof scripts. 
While working on the formal proofs, we noticed patterns in the type of algebraic
manipulations performed. The next step would be to identify these
patterns and if they occur repeatedly, abstract them away either as
helper lemmas or new tactics using \coqe{Ltac}.


\bibliographystyle{plain}

\bibliography{biblio}

\begin{thebibliography}{10}

\bibitem{DAI}
The {M}aker {P}rotocol: {M}aker{DAO}'s {M}ulti-{C}ollateral {D}ai ({MCD})
  {S}ystem.
\newblock [{O}nline], 2017.
\newblock \url{https://makerdao.com/en/whitepaper/}.

\bibitem{CovalJurekStafford2009}
Joshua Coval, Jakub Jurek, and Erik Stafford.
\newblock The economics of structured finance.
\newblock {\em Journal of Economic Perspectives}, 23(1):3--25, 2009.

\bibitem{DeMarzo2005}
Peter~M. DeMarzo.
\newblock The pooling and tranching of securities: A model of informed
  intermediation.
\newblock {\em The Review of Financial Studies}, 18(1):1--35, 2005.

\bibitem{GortonZhang2023}
Gary~B. Gorton and Jeffery~Y. Zhang.
\newblock Taming wildcat stablecoins.
\newblock {\em The University of Chicago Law Review}, 90(3):909--971, 2023.

\bibitem{KlagesMundt2020}
Ariah Klages-Mundt, Dominik Harz, Lewis Gudgeon, Jun-You Liu, and Andreea
  Minca.
\newblock Stablecoins 2.0: Economic foundations and risk-based models.
\newblock In {\em Proceedings of the 2nd ACM Conference on Advances in
  Financial Technologies (AFT '20)}. ACM, 2020.

\bibitem{KlagesMundtMinca}
Ariah Klages-Mundt and Andreea Minca.
\newblock (in)stability for the blockchain: Deleveraging spirals and stablecoin
  attacks.
\newblock arXiv:1906.02152, 2021.
\newblock Version of March 3, 2021.

\bibitem{Merton74}
Robert~C. Merton.
\newblock On the pricing of corporate debt: The risk structure of interest
  rates.
\newblock {\em The Journal of Finance}, 29(2):449--470, 1974.

\bibitem{10.1007/978-3-030-79876-5_37}
Leonardo~de Moura and Sebastian Ullrich.
\newblock The lean 4 theorem prover and programming language.
\newblock In {\em Automated Deduction – CADE 28: 28th International
  Conference on Automated Deduction, Virtual Event, July 12–15, 2021,
  Proceedings}, page 625–635, Berlin, Heidelberg, 2021. Springer-Verlag.

\bibitem{Nipkow-Paulson-Wenzel:2002}
Tobias Nipkow, Lawrence~C. Paulson, and Markus Wenzel.
\newblock {\em Isabelle/HOL -- A Proof Assistant for Higher-Order Logic},
  volume 2283 of {\em LNCS}.
\newblock Springer, 2002.

\bibitem{rocq}
{Rocq}.
\newblock {Rocq Theorem Prover}.
\newblock \url{https://rocq-prover.org/}, Retrieved in July/2025.

\bibitem{SeigniorageShares}
Robert Sams.
\newblock A {N}ote on {C}ryptocurrency {S}tabilisation: {S}eigniorage {S}hares.
\newblock [{O}nline], 2014.
\newblock
  \url{https://blog.bitmex.com/wp-content/uploads/2018/06/A-Note-on-Cryptocurrency-Stabilisation-Seigniorage-Shares.pdf}.

\bibitem{rocq-stdlib-floats}
{The Rocq Development Team}.
\newblock {\em Rocq Standard Library: Module {\texttt{Stdlib.Floats.Floats}}}.
\newblock Inria Rocquencourt, 2025.
\newblock Provides machine-level floating-point types and operations.

\bibitem{rocq-stdlib-qarith}
{The Rocq Development Team}.
\newblock {\em Rocq Standard Library: Module {\texttt{Stdlib.QArith.QArith}}}.
\newblock Inria Rocquencourt, 2025.
\newblock Provides rational number arithmetic on the type \texttt{Q} (fractions
  of integers).

\bibitem{rocq-stdlib-reals}
{The Rocq Development Team}.
\newblock {\em Rocq Standard Library: Module {\texttt{Stdlib.Reals.Reals}}}.
\newblock Inria Rocquencourt, 2025.
\newblock Provides the real number axiomatization and core analysis theorems on
  the type \texttt{R}.

\bibitem{StablecoinEncyclopediaArticle}
Bruno Woltzenlogel~Paleo.
\newblock {\em Stablecoin}, pages 1--5.
\newblock Springer Berlin Heidelberg, Berlin, Heidelberg, 2019.

\bibitem{DjedShu}
Zahnentferner and Yogesh Agrawal.
\newblock Djed shu: A stablecoin protocol with two oracle prices.
\newblock 1st Stability Workshop, 2025.
\newblock \url{}.

\bibitem{OrbOracle}
Zahnentferner, Sarthak Dengre, and Luca D'Angelo.
\newblock Orb: Decentralized and sustainable oracles.
\newblock 1st Stability Workshop, 2025.
\newblock \url{}.

\bibitem{DjedEprint}
Joachim Zahnentferner, Dmytro Kaidalov, Jean-Fr\'ed\'eric Etienne, and Javier
  D\'iaz.
\newblock Djed: A formally verified crypto-backed pegged algorithmic
  stablecoin.
\newblock Cryptology ePrint Archive, Report 2021/1069, 2021.
\newblock \url{https://eprint.iacr.org/2021/1069}.

\bibitem{DjedICBC2023}
Joachim Zahnentferner, Dmytro Kaidalov, Jean-Fr\'ed\'eric Etienne, and Javier
  D\'iaz.
\newblock Djed: A formally verified crypto-backed pegged autonomous stablecoin.
\newblock In {\em IEEE International Conference on Blockchain and
  Cryptocurrency}, 2023.
\newblock \url{https://icbc2023.ieee-icbc.org/program/icbc-2023-final-program}.

\end{thebibliography}

\newpage
\appendix

\section{Proof of Theorem \ref{theorem:MonotonicEquityIncrease}} \label{sec:appendix_theorem_proofs}

\TheoremMonotonicEquityIncrease*
\begin{proof}
  Let $A = \{ \fission, \fusion, \betaPlus, \betaMinus \}$ be the set of four fundamental actions in the Gluon protocol: fission, fusion, beta-decay plus, and beta-decay minus, respectively. Since we assume that the neutron target price remains constant between actions, for each possible value of the fusion ratio, $q$, before and after the action, we show what the equity per volatile tokeon is when applying the corresponding action on an arbitrary reactor state $\ket{R, \Sn, \Sp} \in \mathbb{R}_{>0}^{3}$.
  \begin{itemize}
    \item $a = \fission$
    \begin{itemize}
      \item $\fission \ket{R,\Sn,\Sp} = \ket{R + \fission_{\text{\asset}}, \Sn + \fission_{\n}, \Sp + \fission_{\p}}$
      \item     
        \begin{align}
          \PpAfterFission &= \frac{E^{\downarrow}}{\SpAfterFission} \\
                          &= \frac{(1-\qAfterFission)\RAfterFission}{\SpAfterFission}  \\
                          &= \frac{(1-\qAfterFission)(R+\fission_{\text{\asset}})}{\Sp + \fission_{\p}} \\
                          &= \frac{(1-\qAfterFission)(R+m)}{\Sp + \frac{(1-\feeFission)m\Sp}{R}} \\
                          &= (1-\qAfterFission)\frac{R}{\Sp}\frac{(1+\frac{m}{R})}{(1 + \frac{(1-\feeFission)m}{R})} \\
                          &= \frac{(1-\qAfterFission)R\alpha}{\Sp}, \alpha > 1
        \end{align}
      \item Case 1: $q = \qStar, \qAfterFission = \qStar$
        \begin{align}
          &= \frac{(1-\qStar)R\alpha}{\Sp} \\ 
          &> \frac{E}{\Sp} \\ 
          &= \Pp
        \end{align}
         Since $\qStar < \frac{\Pnt\Sn}{R\alpha} < \frac{\Pnt\Sn}{R}$, this case is possible if $\Pnt > \frac{\qStar R}{\Sn}$.
      \item Case 2: $q = \qStar, \qAfterFission = \frac{\Pnt\SnAfterFission}{\RAfterFission} = \frac{\Pnt\Sn}{R\alpha}< \qStar$
        \begin{align}
          &= \frac{(1 - \frac{\Pnt\Sn}{R\alpha})R\alpha}{\Sp} \\ 
          &> \frac{(1-\qStar)R\alpha}{\Sp} \\
          &> \frac{E}{\Sp} \\
          &= \Pp
        \end{align}
        Since $\frac{\Pnt\Sn}{R\alpha} < \qStar < \frac{\Pnt\Sn}{R}$, this case is possible if $\alpha > \frac{\Pnt\Sn}{\qStar R} > 1$.
      \item Case 3: $q = \frac{\Pnt\Sn}{R}, \qAfterFission = \frac{\Pnt\SnAfterFission}{\RAfterFission} = \frac{\Pnt\Sn}{R\alpha} < q$
        \begin{align}
          &= \frac{(1 - \frac{\Pnt\Sn}{R\alpha})R\alpha}{\Sp} \\ 
          &= \frac{(1-\frac{q}{\alpha})R\alpha}{\Sp} \\
          &> \frac{(1-q)R\alpha}{\Sp} \\
          &> \frac{E}{\Sp} \\
          &= \Pp
        \end{align}
        This case is possible by definition since $\alpha > 1$.
      \item Case 4: $q = \frac{\Pnt\Sn}{R}, \qAfterFission = \qStar < \frac{\Pnt\SnAfterFusion}{\RAfterFusion} = \frac{\Pnt\Sn}{R\alpha} < q$
        \\ Since we assume the neutron target price remains constant between actions, this case is not possible.
    \end{itemize}

    \item $a = \fusion$
    \begin{itemize}
      \item $\fusion \ket{R, \Sn, \Sp} = \ket{R - \fusion_{\text{\asset}}, \Sn - \fusion_{\n}, \Sp - \fusion_{\p}}$
      \item     
        \begin{align}
          \PpAfterFusion &= \frac{E^{\uparrow}}{\SpAfterFusion} \\
                         &= \frac{(1-\qAfterFusion)\RAfterFusion}{\SpAfterFusion} \\
                         &= \frac{(1-\qAfterFusion)(R - \fusion_{\text{\asset}})}{\Sp - \fusion_{\p}} \\
                         &= \frac{(1-\qAfterFusion)(R - (1-\feeFusion)m)}{\Sp - \frac{m\Sp}{R}} \\
                         &= (1-\qAfterFusion)\frac{R}{\Sp}\frac{(1-\frac{(1-\feeFusion)m}{R})}{(1-\frac{m}{R})} \\
                         &= \frac{(1-\qAfterFusion)R\alpha}{\Sp}, \alpha > 1
        \end{align}
      \item Case 1: $q = \qStar, \qAfterFusion = \qStar$
        \begin{align}
          &= \frac{(1-\qStar)R\alpha}{\Sp} \\ 
          &> \frac{E}{\Sp} \\ 
          &= \Pp
        \end{align}
        Since $\qStar < \frac{\Pnt\Sn}{R\alpha} < \frac{\Pnt\Sn}{R}$, this case is possible if $\Pnt > \frac{\qStar R}{\Sn}$.
      \item Case 2: $q = \qStar, \qAfterFusion = \frac{\Pnt\SnAfterFusion}{\RAfterFusion} = \frac{\Pnt\Sn}{R\alpha} < \qStar$
        \begin{align}
          &= \frac{(1-\frac{\Pnt\Sn}{R\alpha})R\alpha}{\Sp} \\ 
          &> \frac{(1-\qStar)R\alpha}{\Sp} \\
          &> \frac{E}{\Sp} \\ 
          &= \Pp
        \end{align}
        Since $\frac{\Pnt\Sn}{R\alpha} < \qStar < \frac{\Pnt\Sn}{R}$, this case is possible if $\alpha > \frac{\Pnt\Sn}{\qStar R} > 1$.     
      \item Case 3: $q = \frac{\Pnt\Sn}{R}, \qAfterFusion = \frac{\Pnt\SnAfterFusion}{\RAfterFusion} = \frac{\Pnt\Sn}{R\alpha} < q$
        \begin{align}
          &= \frac{(1 - \frac{\Pnt\Sn}{R\alpha})R\alpha}{\Sp} \\ 
          &= \frac{(1-\frac{q}{\alpha})R\alpha}{\Sp} \\
          &> \frac{(1-q)R\alpha}{\Sp} \\
          &> \frac{E}{\Sp} \\ 
          &= \Pp
        \end{align}
        This case is possible by definition since $\alpha > 1$.
      \item Case 4: $q = \frac{\Pnt\Sn}{R}, \qAfterFusion = \qStar < \frac{\Pnt\SnAfterFusion}{\RAfterFusion} = \frac{\Pnt\Sn}{R\alpha} < q$
        \\ Since we assume the neutron target price remains constant between actions, this case is not possible.
      \end{itemize}

    \item $a = \betaPlus$
    \begin{itemize}
      \item $\betaPlus \ket{R, \Sn, \Sp} = \ket{R, \Sn + \betaPlus_{\n}, \Sp - \betaPlus_{\p}}$
      \item     
        \begin{align}
          \PpAfterBetaPlus &= \frac{E^{+}}{\SpAfterBetaPlus} \\
                           &= \frac{(1-\qAfterBetaPlus)\RAfterBetaPlus}{\SpAfterBetaPlus} \\
                           &= \frac{(1-\qAfterBetaPlus)R}{\Sp - \betaPlus_{\p}} \\
                           &= \frac{(1-\qAfterBetaPlus)R}{\Sp - m} \\
                           &= (1-\qAfterBetaPlus)\frac{R}{\Sp\left(1-\frac{m}{\Sp}\right)} \\
                           &= \frac{(1-\qAfterBetaPlus)R\alpha}{\Sp}, \alpha > 1 
        \end{align}
      \item Case 1: $q = \qStar, \qAfterBetaPlus = \qStar$
        \begin{align}
          &= \frac{(1-\qStar)R\alpha}{\Sp} \\ 
          &> \frac{E}{\Sp} \\ 
          &= \Pp
        \end{align}
        Since $\qStar < \frac{\Pnt\Sn}{R} < \frac{\Pnt\Sn\tilde{\alpha}}{R}$, this case is possible if $\Pnt > \frac{\qStar R}{\Sn}$, where $\tilde{\alpha} = (1 + \frac{m(1-\feeBetaPlus)(1-q)}{q\Sp}) > 1$.
      \item Case 2: $q = \qStar, \qAfterBetaPlus = \frac{\Pnt\SnAfterBetaPlus}{\RAfterBetaPlus} = \frac{\Pnt\Sn\tilde{\alpha}}{R} < \qStar$
        \\ Since we assume the neutron target price remains constant between actions, this case is not possible.
      \item Case 3: $q = \frac{\Pnt\Sn}{R}, \qAfterBetaPlus = \frac{\Pnt\SnAfterBetaPlus}{\RAfterBetaPlus} = \frac{\Pnt\Sn\tilde{\alpha}}{R} < \qStar$
        \begin{align}
          &= \frac{(1 - \frac{\Pnt\Sn\tilde{\alpha}}{R})R\alpha}{\Sp} \\ 
          &= \frac{(1-q\tilde{\alpha})R}{\Sp} \\
          &= \frac{(1-q(1 + \frac{m(1-\feeBetaPlus)(1-q)}{q\Sp}))R\alpha}{\Sp} \\
          &= \frac{((1-q)-\frac{m(1\feeBetaPlus)(1-q)}{\Sp})R\alpha}{\Sp} \\
          &= \frac{(1-q)R}{\Sp}\frac{(1-\frac{m(1-\feeBetaPlus)}{\Sp})}{(1-\frac{m}{\Sp})} \\
          &> \frac{E}{\Sp} \\ 
          &= \Pp
        \end{align}
        Since $\frac{\Pnt\Sn}{R} < \frac{\Pnt\Sn\tilde{\alpha}}{R} < \qStar$, this case is possible if $1 < \tilde{\alpha} < \frac{\qStar R}{\Pnt\Sn}$.
      \item Case 4: $q = \frac{\Pnt\Sn}{R}, \qAfterBetaPlus = \qStar < \frac{\Pnt\SnAfterBetaPlus}{\RAfterBetaPlus} = \frac{\Pnt\Sn\tilde{\alpha}}{R}$
        \begin{align}
          &= \frac{(1-\qStar)R\alpha}{\Sp} \\
          &> (1 - \frac{\Pnt\Sn\tilde{\alpha}}{R})\frac{R\alpha}{\Sp} \\ 
          &= (1 - q(1 + \frac{m(1-\feeBetaPlus)(1-q)}{q\Sp}))\frac{R\alpha}{\Sp} \\
          &= (1-q)\frac{R}{\Sp}\frac{(1-\frac{m(1-\feeBetaPlus)}{\Sp})}{(1-\frac{m}{\Sp})} \\
          &> \frac{E}{\Sp} \\ 
          &= \Pp
        \end{align}
        Since $\frac{\Pnt\Sn}{R} < \frac{\Pnt\Sn\tilde{\alpha}}{R} < \qStar$, this case is possible if $1 < \frac{\qStar R}{\Pnt\Sn} < \tilde{\alpha}$.
    \end{itemize}

    \item $a = \betaMinus$
    \begin{itemize}
      \item $\betaMinus \ket{R, \Sn, \Sp} = \ket{R, \Sn - \betaMinus_{\n}, \Sp + \betaMinus_{\p}}$
      \item     
        \begin{align}
          \PpAfterBetaMinus &= \frac{E^{-}}{\SpAfterBetaMinus} \\
                         &= \frac{(1-\qAfterBetaMinus)\RAfterBetaMinus}{\SpAfterBetaMinus} \\
                         &= \frac{(1-\qAfterBetaMinus)R}{\Sp + \betaMinus_{\p}} \\
                         &= \frac{(1-\qAfterBetaMinus)R}{\Sp + \frac{m(1-\feeBetaMinus)q\Sp}{(1-q)\Sn}} \\
                         &= \frac{(1-\qAfterBetaMinus)R}{\Sp\left(1+\frac{m(1-\feeBetaMinus)q}{(1-q)\Sn}\right)} \\
                         &= \frac{(1-\qAfterBetaMinus)R\alpha}{\Sp}, \alpha < 1
        \end{align}
      \item Case 1: $q = \qStar, \qAfterBetaMinus = \qStar$
        \\ By assumption, we do not consider this case since it would result in a decrease in the equity per volatile tokeon.
      \item Case 2: $q = \qStar, \qAfterBetaMinus = \frac{\Pnt\SnAfterBetaMinus}{\RAfterBetaMinus} = \frac{\Pnt\Sn\tilde{\alpha}}{R} < \qStar$
        \\ By assumption, we do not consider this case since it would result in a decrease in the equity per volatile tokeon, where $\tilde{\alpha} = (1 - \frac{m}{\Sn}) < 1$.
      \item Case 3: $q = \frac{\Pnt\Sn}{R}, \qAfterBetaMinus = \frac{\Pnt\SnAfterBetaMinus}{\RAfterBetaMinus} = \frac{\Pnt\Sn\tilde{\alpha}}{R} < q$
        \begin{align}
          &= \frac{(1 - \frac{\Pnt\Sn\tilde{\alpha}}{R})R\alpha}{\Sp} \\ 
          &= \frac{(1-q\tilde{\alpha})R\alpha}{\Sp} \\
          &= \frac{(1-q(1-\frac{m}{\Sn}))R}{(1+\frac{m(1-\feeBetaMinus)q}{(1-q)\Sn})\Sp} \\
          &= \frac{(1-q)R}{\Sp}\frac{(1-q(1-\frac{m}{\Sn}))}{(1-q(1-\frac{m(1-\feeBetaMinus)}{\Sn}))} \\
          &> \frac{E}{\Sp} \\ 
          &= \Pp
        \end{align}
        This case is possible by definition since $\tilde{\alpha} < 1$.
      \item Case 4: $q = \frac{\Pnt\Sn}{R}, \qAfterBetaMinus = \qStar < \frac{\Pnt\SnAfterBetaMinus}{\RAfterBetaMinus} = \frac{\Pnt\Sn\tilde{\alpha}}{R}$
        \\ Since we assume the neutron target price remains constant between actions, this case is not possible.
    \end{itemize}
  \end{itemize}
\end{proof}

\end{document}